%% file: main.tex
\ifdefined\lmTwoColumn
  \documentclass[10pt, a4paper, twocolumn]{article}
\else
  \documentclass[11pt, a4paper]{article}
\fi
\input{preamble}
\newcommand{\lmLogo}[3]{\raisebox{#1}{\includegraphics[height=#2]{figures/#3}}}
\mathchardef\UrlBigBreakPenalty=10000
\newcommand{\lmIconUrl}[2]{\href{#2}{#1}\kern0.24em\url{#2}}
\newcommand{\lmLogoGithub}{\lmLogo{-0.20ex}{1.75ex}{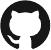}}
\newcommand{\lmLogoHuggingFace}{\lmLogo{-0.22ex}{1.82ex}{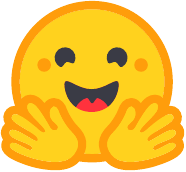}}
\newcommand{\lmLogoZenodo}{\lmLogo{-0.10ex}{1.50ex}{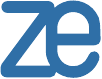}}
\newcommand{\lmLogoLoopMOF}{\lmLogo{-0.22ex}{1.82ex}{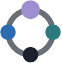}}
\ifdefined\lmTwoColumn
  \usepackage{adjustbox}
  \newenvironment{widefigure}[1][tp]{\begin{figure*}[#1]}{\end{figure*}}
  \newcommand{\lmColFit}[1]{\input{figures/#1.tex}}
\else
  \newenvironment{widefigure}[1][tp]{\begin{figure}[#1]}{\end{figure}}
  \newcommand{\lmColFit}[1]{\input{figures/#1.tex}}
  
\fi
\input{si-labels}

\title{\papertitle}

\begin{document}
\newcommand{\lmAbstract}{%
\begin{abstract}
Generative models could accelerate the discovery of metal--organic frameworks (MOFs), but generating a MOF atom by atom
requires many coupled bonding decisions to agree, and errors compound in unit cells of hundreds of atoms. We introduce
\ours, a two-stage all-atom model in which a small causal transformer writes the composition and cell and a looped
diffusion model places the atoms. Within each sampling step, a weight-tied network loops four times over the atoms and
an explicit bond graph. Each loop revises the bonds proposed by the previous one before the sampler commits them. We use
this model to build the \ours database of 300,000 distinct unconditionally generated structures of up to 500 atoms, each
with its relaxed structure and computed properties. After relaxation, 73.4\% of these structures pass 15 MOFChecker
validity checks, 50.3\% also keep their bond graph (strict validity) and 37.0\% are chemically plausible. Strict
validity remains 47.4\% in cells of more than 150 atoms. \ours also rediscovers three QMOF structures that were held out
from training and correspond to experimentally synthesised frameworks in the Cambridge Structural Database,
demonstrating the model can generate real materials rather than merely imagined ones. The \ours database offers a new
pool of reasonable candidate materials, both for screening and for training the next generation of generative models.
\end{abstract}}
\newcommand{\lmCodeNote}{{\renewcommand\thefootnote{}\footnotetext{\lmIconUrl{\lmLogoLoopMOF}{https://loopmof.com}}}}
\ifdefined\lmTwoColumn
  \onecolumn
  \maketitle\lmCodeNote
  {\centering\begin{minipage}{6.27in}\let\small\normalsize\lmAbstract\end{minipage}\par}
  \twocolumn
\else
  \maketitle\lmCodeNote
  \lmAbstract
\fi

\ifdefined\lmTwoColumn\else\newpage\fi

\section{Introduction}
\label{sec:intro}

One of the most exciting goals of machine learning in materials science is to learn from known crystal structures and
generate new materials (e.g.~\cite{xie2022cdvae,zeni2025mattergen}). Metal--organic frameworks (MOFs) are a
demanding test case for this goal because of their structural complexity and metal coordination chemistry. A MOF is a
porous crystal in which metal ions or clusters (nodes) are connected by organic ligands (linkers). Varying the nodes
and linkers tunes the pore size and chemistry, which makes MOFs promising for gas storage, separation and catalysis
\cite{furukawa2013mof,li2009separation,lee2009catalysis}. The linkers bind the metals through donor atoms such as
carboxylate oxygens or nitrogens, and each metal adopts a characteristic coordination number and geometry. The repeating periodic unit (unit cell)
can contain hundreds of atoms, and their covalent and coordination bonds must be mutually consistent.

Existing generative models for MOFs represent a framework either as building blocks or as individual atoms.
Block-based models follow reticular chemistry, in which a MOF is designed from metal nodes, organic linkers and a target
topology \cite{wilmer2012hypothetical,colon2017tobacco,lee2021pormake}. They generate far fewer units than there are atoms, and the chemistry of each block
can be checked independently. The difficulty shifts to assembly, because the blocks must connect at the correct
distances and angles in a periodic framework. Rule-based assembly requires a predefined topology and compatible blocks.
GHP-MOFassemble generates linkers with a diffusion model and combines them with one of three metal nodes in a primitive
cubic topology \cite{park2024ghpmofassemble}. MOFGPT uses a GPT model to generate MOFid strings, which encode the
blocks and topology, and leaves the three-dimensional assembly to a separate step \cite{badrinarayanan2025mofgpt}.
Learned assembly removes the need for a predefined topology. MOFDiff diffuses the identities and positions of
coarse-grained blocks and then reconstructs the atoms with an assembly algorithm \cite{fu2024mofdiff}, and MOFFlow-2
generates new blocks as SMILES strings and positions them by flow matching \cite{kim2025mofflow,kim2025mofflow2}. However,
block-based models limit novelty, because the nodes and their connections to the linkers are usually taken from known
MOFs \cite{simkus2025mofasa}.

All-atom models need neither blocks nor assembly, so nodes, linkers and topology can all be new
\cite{simkus2025mofasa}. In return, they must generate every atom of the unit cell. Many do so in two stages. The
first fixes the composition, that is, the elements and the number of atoms of each, and the second places the atoms.
In crystal structure prediction, DiffCSP and FlowMM perform only the second stage, for a given composition
\cite{jiao2023diffcsp,miller2024flowmm}. CDVAE predicts the composition and cell from a latent code
\cite{xie2022cdvae}, SGEquiDiff samples binned cell parameters, elements and Wyckoff positions
\cite{chang2025sgequidiff}, and MOFGen proposes compositions with a large language model \cite{inizan2025mofgen}.
All three then place the atoms by diffusion. FlowLLM and CrysLLMGen generate the whole crystal as text with a
fine-tuned large language model and refine the positions and cell by flow matching or diffusion
\cite{sriram2024flowllm,khastagir2025crysllmgen}. This two-stage design reflects the nature of the variables. The
composition is discrete, whereas the atomic positions are continuous, and the two are suited to different classes of
model. Latent diffusion models such as ADiT and Mofasa instead keep discrete variables out of the diffusion process.
An autoencoder maps each structure to continuous latents, diffusion operates on these latents, and the decoder recovers
the atom types by classification \cite{joshi2025adit,simkus2025mofasa}. On QMOF \cite{rosen2021qmof,rosen2022qmof}, ADiT reported that 15.7\% of its samples pass 15 MOFChecker checks
\cite{joshi2025adit,jin2025mofchecker}, and Mofasa that 52.9\% pass the same checks, or 59.9\% after
relaxation with a machine-learned interatomic potential \cite{simkus2025mofasa}. About 80\% of QMOF structures
pass these checks. The validity of generated samples also falls as cells grow, and Mofasa reported only 5\% for
unconditional samples of 500 atoms \cite{simkus2025mofasa}.

This gap reflects two difficulties of all-atom generation. The first lies in the diffusion model itself. Generating a MOF atom by
atom involves many coupled bonding decisions, such as which metal a carboxylate oxygen binds, whether a nitrogen
coordinates a metal or bonds to a carbon of a neighbouring fragment, and whether six carbons close a ring. Each
decision concerns one pair of atoms and constrains the decisions for neighbouring pairs. A standard diffusion model
nevertheless makes all of these decisions in a single forward pass per sampling step, and the sampler commits them
stochastically, so mutually inconsistent decisions can persist into the generated structure. The second difficulty
is scale. Because a structure is valid only if all of its bonds are right, errors compound in cells of hundreds of
atoms, and large cells are the hardest to generate.

\newcommand{\lmFigArch}{%
\begin{widefigure}[tp]
\centering
\input{figures/fig_architecture.tex}
\caption{\textbf{Architecture of \ours.} (a) The stage-1 token sequence of MOF-5 as stored in QMOF. (b) Stage~2.
Top, the sampling trajectory, drawn without the restarts of Figure~\ref{fig:schedule}a. Bottom, the network of stage 2 within the
marked step at $\sigma = 1$\,\AA, with one loop shown in Figure~\ref{fig:pass}. Grey line, the noisy input
$\mathbf{x}_\sigma, \mathbf{e}_\sigma$ that every loop reads;
curved arrows, the bond estimates and damped positions handed to the next loop; upward arrows, the shared readout. Other symbols follow
Section~\ref{sec:stage2}, and the structures are schematic.}
\label{fig:arch}
\end{widefigure}}
\lmFigArch

In this work, we propose \ours, a two-stage all-atom generative model that addresses the above difficulties
(Figure~\ref{fig:arch}). To let coupled bonding decisions inform each other, we loop the network of the second stage. Within each sampling
step, a stack of four weight-tied transformer blocks loops four times over the atoms and an explicit bond graph, and each loop
revises the bonds proposed by the previous one before the sampler commits any of them. To our knowledge, this is the
first looped diffusion model for periodic crystals. The sampler also returns to the noise levels at which the bonding
arrangement is determined and draws it again. By making each bonding decision more reliable, the loops also address
scale, and the model is trained on cells of up to 500 atoms. Both stages are then fine-tuned against a chemistry check
that is never used during generation. As a result, stage~2 learns from verified repairs of its own failures. Stage~1 writes the
composition and cell as tokens with a small causal transformer and learns to favour the proposals that stage~2 turns
into chemically valid structures. Across 300,000 distinct unconditional samples of up to 500 atoms, 73.7\% pass the 15
MOFChecker checks as generated, 50.3\% pass them after relaxation with their bond graph unchanged (strict-valid) and
37.0\% are chemically plausible. In cells of more than 150 atoms, strict validity remains 47.4\%.

\section{The \ours Architecture}
\label{sec:method}

\ours generates a MOF in two stages (Figure~\ref{fig:arch}). We describe a structure by its composition $c$ (the number
of atoms of each element, which fixes the total $N$), its cell $L$ (lattice vectors as rows), the fractional
coordinates $\mathbf{x}\in[0,1)^{N\times 3}$ of its atoms and its bond graph $\mathbf{e}\in\{0,1\}^{N\times N}$. Stage~1
models the composition and the cell, and stage~2 models the coordinates and the bonds given them,
\begin{equation}
  p(c, L, \mathbf{x}, \mathbf{e}) = p(c, L)\; p(\mathbf{x}, \mathbf{e} \mid c, L).
\end{equation}
To generate a structure, stage~1 samples a token sequence, which is decoded into $c$ and $L$. Stage~2 then starts from random coordinates and a random bond graph in that cell and
denoises both jointly with a looped network. Its sampler re-noises the current estimate
several times at selected noise levels and denoises it again (Section~\ref{sec:sampler}). Both stages are first trained
on QMOF and then fine-tuned on their own outputs.

\subsection{Stage 1: Composition and Cell Model}
\label{sec:stage1}

Stage 1 models $p(c, L)$ with a causal transformer of four layers (width 256, 8 heads) and 3.9M parameters. It is
trained on QMOF by cross-entropy and fine-tuned on what stage 2 can build (Section~\ref{sec:verifier}), in about 35 minutes on CPUs,
and sampled at temperature 1. Its token sequence (Figure~\ref{fig:arch}a) starts with one (element, count) pair per
element, in descending atomic number, so metals come first and hydrogen last. The counts
total at most 500 atoms, which covers all of QMOF. After a separator come the volume per atom (256 logarithmic
bins on 4--80\,\AA$^3$), the three cell lengths (256 logarithmic bins on 3--60\A) and the three angles
(0.25$^\circ$ bins on 60--120$^\circ$). Binning turns these continuous quantities into discrete
tokens, which suit a transformer better than continuous values, and cross-entropy over the bins learns their full
distribution rather than a mean. This matters for the volume, because one formula can form frameworks of different
density (22\% of QMOF formulas with several structures differ in volume per atom by more than 15\%) and an average
volume can fit none of them.
To decode a sample, lengths and the volume are drawn log-uniformly within their bins and angles are set to the bin centre,
which keeps exact 90$^\circ$ and 120$^\circ$ angles. The cell is then scaled isotropically to $N$ times the volume per
atom and Niggli-reduced, so the lengths set its shape and the volume its density.

Getting the volume right matters because stage 2 places the atoms in the cell it is given and cannot correct it.
The same stage 1 trained without the volume token writes only the six lattice tokens, and their product drifts. For
real held-out compositions, 44\% of the cells of this lattice-only stage 1 were more than 15\% off the true volume,
against 23\% for a regression on composition. On the same compositions, 29.0\% of samples passed stage 1's chemistry
check in their true cells but only 22.4\% in the lattice-only cells. Little was lost
where their volume was within 5\% of the true one. Writing the volume first, which we call density-first, brings 69\%
of cells within 15\% of the true volume, against 56\% for the lattice-only stage 1 (both before fine-tuning). With the fine-tune, the density-first stage 1 also matches the real
distribution of volume per atom more closely (Wasserstein distance to the validation set 0.22\,\AA$^3$, against
0.68\,\AA$^3$ for the lattice-only stage 1).

\subsection{Stage 2: Looped Diffusion Model}
\label{sec:stage2}

Stage 2 models $p(\mathbf{x}, \mathbf{e} \mid c, L)$ by diffusing the coordinates and the bond graph jointly.

\paragraph{Noising.} Coordinates receive variance-exploding Gaussian noise in Cartesian space and are wrapped into the
cell,
\begin{equation}
  \mathbf{x}_\sigma = \big(\mathbf{x}_0 + \boldsymbol{\epsilon}\,L^{-1}\big) \bmod 1, \qquad
  \boldsymbol{\epsilon}\sim\mathcal{N}(\mathbf{0},\sigma^2 I),
\end{equation}
with the mean noise over atoms removed. The per-axis noise level $\sigma$ runs geometrically from 0.03\A to
$\sigma_{\max}=0.6\times$ the longest lattice vector, where the wrapped distribution is nearly uniform. Each atom pair
carries one bond bit from MOFChecker's bond rule, with periodic images collapsed. A clean bit survives with probability
\begin{equation}
  \bar a(\sigma) = \exp\!\big(-(\sigma/\sigma_e)^2\big), \qquad \sigma_e = 1.5\A,
\end{equation}
and is otherwise redrawn from the marginal bond density of the data and the marginal transition of DiGress
\cite{vignac2023digress}, which at high noise the graph is an Erd\H{o}s--R\'enyi graph of the mean degree for the data. Diffusing a
graph jointly with coordinates follows MiDi and EQGAT-diff for molecules \cite{vignac2023midi,le2024eqgat}.

\paragraph{Network.} The network is a pre-LN transformer with adaLN-Zero conditioning \cite{peebles2023dit} on $\sigma$
and its ratios to the three cell lengths. Attention is biased by minimum-image distances, and its values carry relative direction
vectors and periodic Fourier features of fractional differences, so the network sees no absolute positions. A pair
representation $\mathbf{z}$ (width 384) with triangle updates, as in AlphaFold2 \cite{jumper2021alphafold}, runs
alongside the token states $\mathbf{h}$ of the atoms and the cell. The model has width 1,280, 20 heads and 189M
parameters. Its layers form one head block, four looped blocks and one tail block, chosen together with the widths by
a screen of six settings (Section~\ref{app:arch-screen}). The looped blocks and one pair block that updates
$\mathbf{z}$ share their weights and run $K=4$ times per sampling step, and we call each run a \emph{loop}. Weight-tied depth of this kind goes back to Universal Transformers
\cite{dehghani2019universal} and looped transformers \cite{giannou2023looped}, and looped diffusion models have recently
been applied to text \cite{lee2026loopmdm} and images \cite{goyal2026elt,chng2026loopeddit}.

\begin{figure}[t]
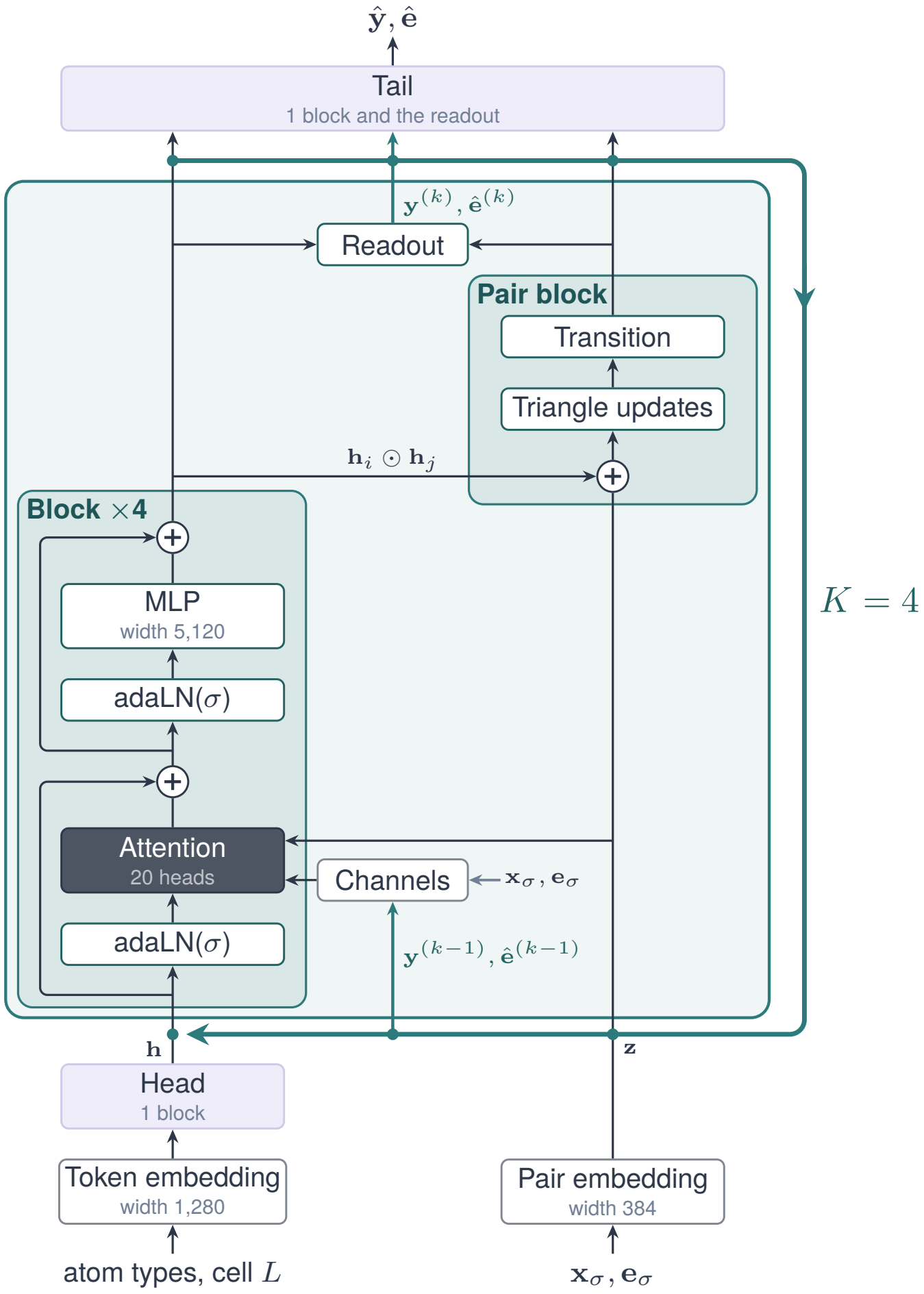

\centering
\lmColFit{fig_pass}
\caption{\textbf{The looped network of one sampling step.} The teal arrow hands $\mathbf{h}$, $\mathbf{z}$ and the
estimate of each loop to the next. Learned projections of $\mathbf{h}_i$ and $\mathbf{h}_j$ enter $\mathbf{z}_{ij}$
through their elementwise product. The pair block and the readout also read the channels.}
\label{fig:pass}
\end{figure}

\paragraph{The loops.} After each loop $k$ (Figure~\ref{fig:pass}), an EGNN-style readout
\cite{satorras2021egnn} proposes a
position estimate, and a pair head gives a bond estimate $\hat{\mathbf{e}}^{(k)}$. The position estimate is
\begin{equation}
\ifdefined\lmTwoColumn
\begin{split}
  \tilde{\mathbf{y}}^{(k)}_i = \mathbf{y}^{(k-1)}_i &+ \tfrac{1}{n_i}\textstyle\sum_{j\in\mathcal{N}(i)}
  w_{ij}\,\phi(\mathbf{h}_i,\mathbf{h}_j,\mathbf{z}_{ij},d_{ij})\\
  &\times\big(\mathbf{y}^{(k-1)}_j-\mathbf{y}^{(k-1)}_i\big),
\end{split}
\else
  \tilde{\mathbf{y}}^{(k)}_i = \mathbf{y}^{(k-1)}_i + \tfrac{1}{n_i}\textstyle\sum_{j\in\mathcal{N}(i)}
  w_{ij}\,\phi(\mathbf{h}_i,\mathbf{h}_j,\mathbf{z}_{ij},d_{ij})\,\big(\mathbf{y}^{(k-1)}_j-\mathbf{y}^{(k-1)}_i\big),
\fi
\end{equation}
with minimum-image differences and distances $d_{ij}$, neighbours $\mathcal{N}(i)$ within 6\A, a smooth cutoff
$w_{ij} = \tfrac12\big(1 + \cos(\pi d_{ij}/6\,\text{\AA})\big)$ and $n_i = 1 + \sum_j w_{ij}$. The carried estimate moves
part of the way,
$\mathbf{y}^{(k)} = \mathbf{y}^{(k-1)} + \lambda(\sigma)\,(\tilde{\mathbf{y}}^{(k)} - \mathbf{y}^{(k-1)})$ with a
damping $\lambda(\sigma)\in(0,1)$ learned from the same conditioning, and the distance, periodic-difference and bond channels of the attention are
recomputed from $\mathbf{y}^{(k)}$ and $\hat{\mathbf{e}}^{(k)}$, so each loop sees the geometry and bonds the previous
loop produced next to the unchanged noisy input. The tail applies the same readout once more and returns the
output $\hat{\mathbf{y}}, \hat{\mathbf{e}}$ of the network. The start $\mathbf{y}^{(0)}, \hat{\mathbf{e}}^{(0)}$ is the previous
sampling step's output, entering as self-conditioning \cite{chen2023analogbits}; without one, $\mathbf{y}^{(0)}$ is the
noisy input.

\paragraph{What a loop does.} The loops used here are not denoising steps. Every loop reads the same noisy input at the same
$\sigma$, and the learned damping, initialised at 0.5, has settled at $\lambda(\sigma) = 0.04$--0.08 (0.030--0.084 over
cells and noise levels from 0.03 to 5\A; 0.007--0.017 in an earlier model at pair width 64), so the positions passed on
barely move.
What the loops revise is the token and pair states and,
with them, the bond estimate, which is fed back undamped. Each loop decides the bond graph again, given the graph the
previous loop proposed.

\paragraph{Training objective.} Every loop is supervised. With $\ell_k = \lVert \tilde{\mathbf{y}}^{(k)} - \pi(\mathbf{x}_0)\rVert^2 /
(\sigma^2 + s_0^2) + \tfrac12\,\mathrm{BCE}(\hat{\mathbf{e}}^{(k)}, \pi(\mathbf{e}_0))$ per atom, $s_0 = 0.5\A$, and
$\ell_{\mathrm{out}}$ the same loss on the output, the loss is
\begin{equation}
  \mathcal{L} = \ell_{\mathrm{out}} + \tfrac12\cdot\tfrac{1}{K}\textstyle\sum_{k=1}^{K}\ell_k ,
\end{equation}
where the norm runs over the minimum-image Cartesian distances of all atoms and the cross-entropy over all atom pairs.
The map $\pi$ is the identity when training from scratch, and in the fine-tunes it reassigns the targets among atoms of
the same element by optimal transport \cite{klein2023eqfm}.
In training, $K$ is drawn anew for every step. Half of the structures draw $\sigma$ log-uniformly over the full range
from 0.03\A to $\sigma_{\max}$ and the other half in 0.3--3.0\A, the range where the layout forms.

\section{Experimental Setup}
\label{sec:setup}

\subsection{Data}
\label{sec:data}

QMOF \cite{rosen2021qmof,rosen2022qmof} holds 20,372 DFT-optimised structures of up to 500 atoms. We
split them at random 80/10/10 into 16,297 training, 2,036 validation and 2,039 test structures.

\subsection{Training}
\label{sec:training}

\paragraph{Training from scratch.} Both stages are trained from scratch on the training split with AdamW, stage 1 by
next-token cross-entropy for 60 epochs (peak learning rate $3\times10^{-4}$, one-cycle schedule, weight decay 0.1,
dropout 0.2, batches of 128 sequences) and stage 2 for 400 epochs, or
35,073 steps, each running a number of loops drawn uniformly from 1 to 4 (peak learning rate $6\times10^{-4}$, 500
warm-up steps and cosine decay, $(\beta_1, \beta_2) = (0.9, 0.95)$, weight decay 0.05, gradient clipping at 1.0,
batches of 256 structures). The learning rate and the loop range of stage 2 were selected as described in
Sections~\ref{app:arch-screen} and~\ref{app:loop-range}. Stage 2 trains on eight graphics compute dies (GCDs) of AMD MI250X GPUs in
43.6 hours, on structures of
all sizes up to 500 atoms; batches of large structures are capped at 360,000 atom pairs, and the loss is reweighted so
that every structure keeps its weight. The model trained from scratch is the \emph{base
model} (\ours{}-base). It is then fine-tuned for stability and for chemistry, and stage 1 is fine-tuned for realisability against the same
check.

\paragraph{Fine-tuning for stability.}
\label{sec:selftrain}
The base model samples 12,000 fresh stage-1 proposals, and each sample is
relaxed with MACE-MP-0 \cite{batatia2023mace} plus D3(BJ) \cite{grimme2010d3,grimme2011bj}, a different potential
from the one used for evaluation. Each sample whose relaxation reaches a maximum force of
0.1\,eV/\AA{} and passes six of the MOFChecker checks (lone molecule,
under-coordinated C and N, over-coordinated C, atomic overlap and exposed metal) becomes a \emph{stability pair} (6,684
pairs). From these pairs stage 2 learns to
map the noised sample, with its own bonds as the noisy bond bits, to the relaxed coordinates and bond graph. A pair that
draws $\sigma < 0.3$\A takes the noised relaxed structure as its input, so that the model is never asked to jump from an
almost clean unrelaxed structure to the relaxed one (the \emph{equilibrium floor}). The pairs join the QMOF training
structures in every epoch, and the fine-tune runs for 4,000 steps at a learning rate of $10^{-4}$.

\paragraph{Fine-tuning for chemistry.}
\label{sec:verifier}
Stability pairs teach stable frameworks but not valid chemistry, since MOFChecker does not test whether the linkers are
valid molecules. Stage 2 is therefore fine-tuned against a chemistry check, which runs only when training data are
built and never during generation. A structure passes the check if, as generated, it passes the same six MOFChecker
checks and meets the three chemistry conditions of plausibility.
Stage 2 learns from verified repairs of its own failures. The stability-tuned model
samples the compositions and cells of 9,000 training structures twice each. For each output that fails the check
(11,080 of 18,000), it makes 16 restart proposals, re-noised to 1.0 or 1.3\A and denoised again, and the passing proposal
closest to the failure becomes the target for the noised failure at $\sigma = 0.7$--$1.3$\A (4,815 pairs). This is
expert iteration \cite{anthony2017exit} of the restart step, with the check in place of a search value. The fine-tune
trains on the repair pairs and the stability pairs for 6,000 steps and gives the final stage-2 model.

\paragraph{Fine-tuning for realisability.} Stage 1 learns from QMOF alone and never sees what stage 2 builds from
its proposals. This fine-tune teaches it to propose the compositions and cells that stage 2 can realise as
structures passing the chemistry check. The final stage-2 model builds two structures from each of 6,000 proposals of
stage 1. Stage 1 is then fine-tuned for 10 epochs by reward-weighted maximum likelihood
\cite{zelikman2022star,gulcehre2023rest}. Each epoch adds to the training sequences 4,000 of these proposals, drawn
with replacement with probability proportional to the share of their two structures that pass the check.
Section~\ref{sec:components} shows what each fine-tune adds.

\subsection{Evaluation}
\label{sec:evaluation}

A sample is \emph{valid} if it passes the 15 MOFChecker checks that ADiT and Mofasa report
\cite{joshi2025adit,simkus2025mofasa}, which keeps our rates comparable with their published ones. The checks require
carbon, hydrogen and a metal and rule out overlapping atoms, over-coordinated C, N and H, under-coordinated C, N,
rare-earth, alkali and alkaline-earth atoms, isolated molecules, exposed metals, suspicious terminal oxo groups and EQeq
partial charges larger than $3e$ in magnitude \cite{jin2025mofchecker}. A check that cannot be completed counts as
failed.
We apply the checks as generated (\emph{unrelaxed}) and after relaxation with Orb-v3
\cite{rhodes2025orbv3} plus D3(BJ) (Fr\'echet cell filter, FIRE \cite{bitzek2006fire}, maximum force 0.05\,eV/\AA, at
most 500 steps). Relaxation removes small errors in the generated positions but can also break and form bonds, leaving a
structure that the model may not have proposed. A sample is therefore \emph{strict-valid} only if it is valid after
relaxation (\emph{relaxed-valid}) and keeps its bond graph under the MOFChecker tuned VESTA cutoffs, as almost all QMOF structures do
(Table~\ref{tab:si-radar}).

These checks do not test whether the linkers are sensible molecules or whether the charges balance. A sample is
\emph{plausible} if it is valid after relaxation and its relaxed structure meets three conditions:
\begin{enumerate}[label=\textbf{\arabic*.}]
  \item Removing the metals leaves only discrete molecules and ions, each with a closed-shell Lewis structure that has
        usual formal charges and no unstable group, such as an organic peroxide.
  \item Their charges balance the metals, with one common oxidation state per metal element. So that an unusual
        charge cannot meet the balance, each molecule or ion may take only the charge of its most aromatic Lewis
        structure or of its least charged one. A catechol linker may therefore count as catecholate ($-2$) or as
        quinone ($0$), but a terephthalate may not count as a quinoid tetra-anion ($-4$).
  \item Every linker has a synthetic-accessibility (SA) score \cite{ertl2009sascore} of at most 4.5, on a scale from 1
        (easy to synthesise) to 10 (hard).
\end{enumerate}
Integer programs decide conditions 1 and 2 exactly, and RDKit \cite{rdkit} computes the SA scores for condition 3.
Finally, dimensionality, the pore-limiting diameter (PLD) on a grid calibrated to Zeo++ \cite{willems2012zeopp} and
scaffold novelty against the training set show whether valid samples are three-dimensional, porous and new.

\section{Results}
\label{sec:results}

\newcommand{\lmTableNovelty}[1]{%
\begin{table}[#1]
\centering
\caption{\textbf{Novelty and overlap with QMOF.} Number ($n$) and share (\%) of the 220,105 relaxed-valid structures of the
\ours database that are new to the 16,297 training structures at each level, and of those that match a training
structure or one of the 4,075 QMOF structures held out from training. Section~\ref{app:novelty} defines the levels and
how matches are found.}
\label{tab:novelty}
\small
\ifdefined\lmTwoColumn
\begin{tabular*}{\columnwidth}{@{\extracolsep{\fill}}lrr@{}}
\toprule
 & $n$ & Share (\%) \\
\midrule
\multicolumn{3}{@{}l}{\textit{New to the training set}} \\
\quad Bond graph & 219,783 & 99.9 \\
\quad Scaffold & 192,550 & 87.5 \\
\quad Metal-node type & 5,407 & 2.5 \\
\quad Linker & 194,634 & 88.4 \\
\quad Topology & 46,735 & 21.2 \\
\addlinespace[4pt]
\multicolumn{3}{@{}l}{\textit{In the training set}} \\
\quad Same bond graph & 322 & 0.1 \\
\quad Same structure & 28 & $<$0.1 \\
\addlinespace[4pt]
\multicolumn{3}{@{}l}{\textit{In the held-out set}} \\
\quad Same bond graph & 41 & -- \\
\quad Same structure & 6 & -- \\
\bottomrule
\end{tabular*}
\else
\setlength{\tabcolsep}{2pt}
\begin{tabular*}{\textwidth}{@{\extracolsep{\fill}}lccccccccc@{}}
\toprule
 & \multicolumn{5}{c}{New to the training set} & \multicolumn{2}{c}{In the training set} & \multicolumn{2}{c}{In the held-out set} \\
\cmidrule(lr){2-6}\cmidrule(lr){7-8}\cmidrule(l){9-10}\addlinespace[3pt]
 & Bond & & Metal-node & & & Same & Same & Same & Same \\
 & graph & Scaffold & type & Linker & Topology & bond graph & structure & bond graph & structure \\
\midrule
$n$ & 219,783 & 192,550 & 5,407 & 194,634 & 46,735 & 322 & 28 & 41 & 6 \\
Share (\%) & 99.9 & 87.5 & 2.5 & 88.4 & 21.2 & 0.1 & $<$0.1 & -- & -- \\
\bottomrule
\end{tabular*}
\fi
\end{table}}
\newcommand{\lmFigDist}{%
\begin{widefigure}[t]
\centering
\input{figures/fig_dist.tex}
\caption{\textbf{Distributions of the generated frameworks.} Strict-valid (150,996) and relaxed-valid (220,105)
structures of the \ours database against the 16,297 QMOF training structures. (a)--(e) Kernel density estimates, which
include values beyond the axis range. (f) Share of structures by dimensionality. (g)--(i) Share of structures
containing each of the six commonest metals, metal nodes and topologies, the last among structures whose single-node
net has a name in CrystalNets.jl~\cite{zoubritzky2022crystalnets}. M$_1$ is a single metal, M$_2$ a dimer and PW a
paddlewheel.}
\label{fig:dist}
\end{widefigure}}

\subsection{Sampling}
\label{sec:sampler}

With the final model we generate the \ours database of 300,000 distinct unconditional samples
(Section~\ref{app:database}). Stage~1 draws a fresh composition and cell for each at temperature 1, of up to 500 atoms
(median 92). Stage~2 builds one structure from each by ancestral steps on a geometric noise grid,
starting from noise at $\sigma_{\max}$.
At each step the clean bond bits are drawn from the
predicted probabilities and noised afresh to the next level, so a committed bond can be revised.

\begin{figure}[t]
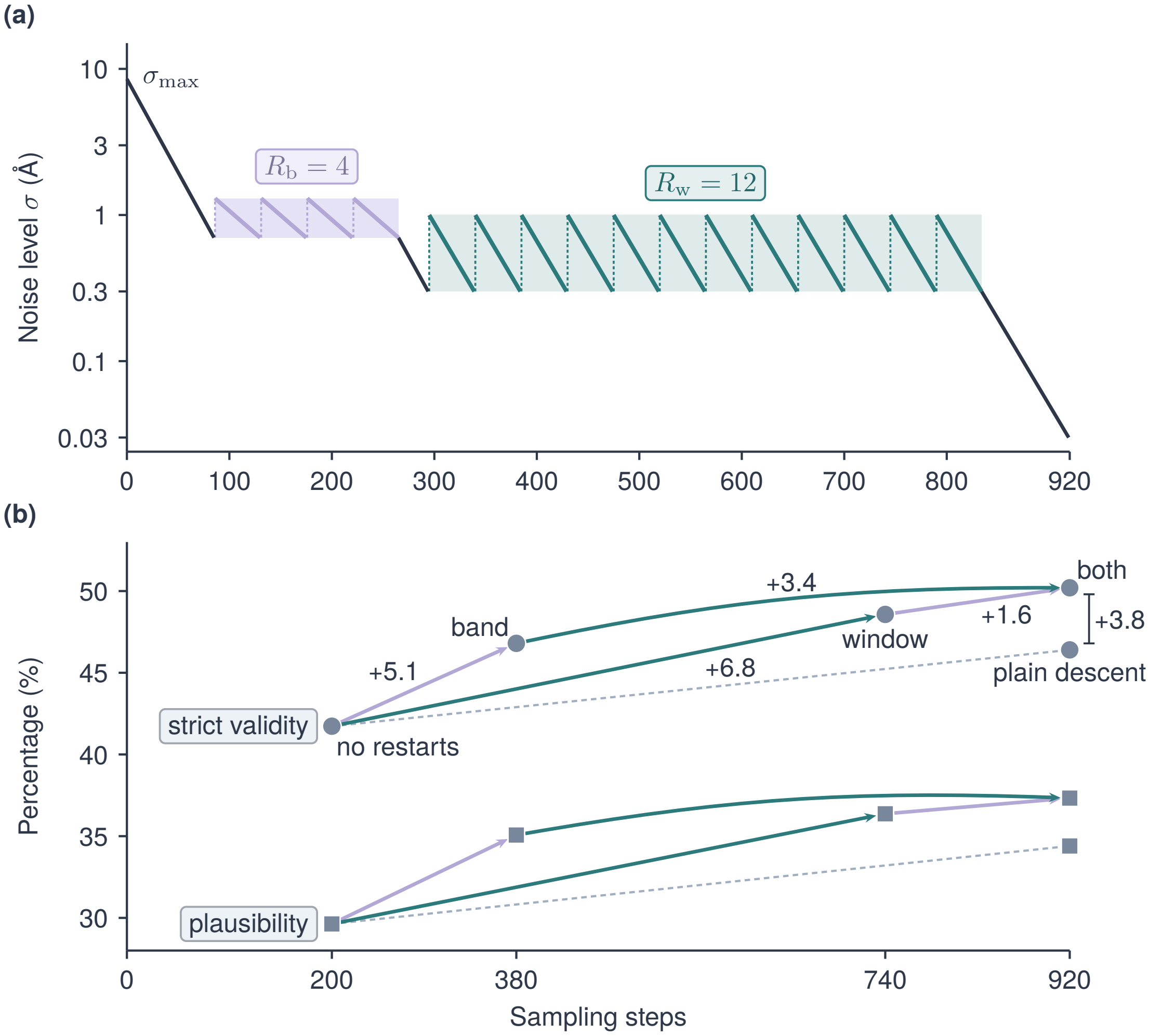

\centering
\lmColFit{fig_sampling}
\caption{\textbf{Sampling.} (a) Noise schedule of one sample (median generated cell, $\sigma_{\max} = 8.5$\,\AA). The
sampler makes $R_{\mathrm{b}}$ restarts in the decision band (purple) and $R_{\mathrm{w}}$ in the window (teal). Shading
marks the noise range of each cycle, and dashed lines mark the restarts. (b) Strict validity and plausibility of the
final model against the number of sampling steps, with and without each restart cycle, on the same 3,000 new stage-1
proposals. Arrows add one cycle and are labelled with its gain in strict validity in percentage points. Dashed lines
lead to a plain descent of the same 920 steps.}
\label{fig:schedule}
\end{figure}

On top of these steps, the sampler runs two restart cycles in the sense of restart sampling \cite{xu2023restart}. A
restart re-noises the current clean estimate, the network's prediction of the noise-free structure, with fresh
Gaussian noise to a higher level and descends again. Both cycles return to the noise levels at which a descent decides
its outcome (Figure~\ref{fig:si-fate}). In a plain descent of the final model, the bond graph is nearly fixed once
$\sigma$ has fallen to 0.7\A, whereas whether the sample ends valid keeps changing until about 0.3\A. The first cycle,
the \emph{decision band}, makes four restarts from 1.3 to 0.7\A. Most of the bond graph is still open at 1.3\A, so
each band restart draws the bonding arrangement largely anew. The second cycle, the \emph{window}, makes twelve
restarts from 1.0 to 0.3\A. Re-noising only to 1.0\A keeps most of the bonds, so the window restarts refine the
arrangement chosen in the band instead of replacing it, and they descend to 0.3\A, where validity is settled. The
full schedule (Figure~\ref{fig:schedule}a) thus descends to 0.7\A, runs the band restarts (45 steps each), descends to
0.3\A, runs the window restarts (45 steps each), and finishes with 85 steps to 0.03\A, after which the clean estimate
is the generated structure.
The numbers of restarts and steps were
chosen by a screen of the sampler settings (Section~\ref{app:sampler-screen}). These 920 sampling steps, each one
evaluation of the network, take about 55\,s per structure in batched sampling on one GCD of an AMD MI250X.

Removing both restart cycles lowers strict validity from 50.2\% to 41.7\% and plausibility from 37.3\% to 29.6\%
(Figure~\ref{fig:schedule}b). On its own, the window cycle adds 6.8 points of strict validity and the band cycle 5.1,
and each adds less once the other runs (3.4 and 1.6 points). The gain is not only the added computation, because a
plain descent of the same 920 steps reaches 46.4\%, 3.8 points below the sampler with both cycles.

\ifdefined\lmTwoColumn\lmTableNovelty{t}\fi

\subsection{Generation Quality}
\label{sec:validity}

\newcommand{\lmFigRadar}[1]{%
\begin{figure}[#1]
\centering
\lmColFit{fig_radar}
\caption{\textbf{Validity and plausibility against Mofasa and QMOF structures.} Share of samples (\%) passing each
test, (a) at all sizes and (b) above 150 atoms. \ours{}-finetuned is 3,000 random samples of the \ours database, and
\ours{}-finetuned (full) is all 300,000. \ours{}-base is the base model on the same stage-1 proposals. Mofasa is 3,000
random samples of MofasaDB, generated by Mofasa's model trained on QMOF. This model is limited to 170 atoms per cell, so
(b) uses 1,000 random MofasaDB samples of 151 to 170 atoms. QMOF is 3,000 structures held out from training.
Table~\ref{tab:si-radar} gives the values and sample counts.}
\label{fig:validity}
\end{figure}}
\ifdefined\lmTwoColumn\lmFigRadar{t}\else\lmFigRadar{tp}\fi

\ours outperforms Mofasa on every measure at all sizes and above 150 atoms
(Figure~\ref{fig:validity}, Table~\ref{tab:si-radar}). \ours{}-base leads Mofasa mainly in strict validity (41.6\% against
27.1\%) and plausibility, whereas their validity after relaxation is similar. The gap in strict validity thus lies in the
bond graph, which a strict-valid sample must keep through relaxation. It survives relaxation in about two thirds of the
base model's samples but in fewer than half of Mofasa's. The base model therefore generates structures that are already
close to an energy minimum, whereas Mofasa relies more on relaxation to repair its samples.

Fine-tuning preserves this stability and makes more samples valid after relaxation. Strict validity rises accordingly to
50.6\%, nearly twice that of Mofasa. For the same reason, plausibility reaches 37.7\%, against 24.1\% for Mofasa. The
plausible share of relaxed-valid samples stays at about half, above that of Mofasa but far below that of QMOF structures
(91.9\%).

\ifdefined\lmTwoColumn\lmFigDist\fi
The advantage of \ours over Mofasa grows for larger, more complex structures (Figure~\ref{fig:validity}b). Above 150 atoms the strict validity of
\ours{}-finetuned stays close to its value at all sizes, whereas that of Mofasa falls to 14.3\%. Even \ours{}-base
reaches more than twice the strict validity of Mofasa at this size.

\subsection{Novelty}
\label{sec:novelty}

\ifdefined\lmTwoColumn\else\lmTableNovelty{tp}\fi

Nearly all generated structures are new (Table~\ref{tab:novelty}). For 99.9\% of them no training structure
has the same bond graph, and 87.5\% stay new even when terminal groups and element labels are ignored. Most
structures therefore differ from the training set in framework connectivity, not only in substituents or metals. New topologies are much rarer and occur in 21.2\% of the structures.

The novelty lies in the organic linkers rather than in the metal nodes. Only 2.5\% of the structures contain a new
metal-node type, and each combines a known node class with a metal or combination of metals that the
class never holds in training. The commonest are Sm, Al and In dimers. By contrast, 88.4\%
contain at least one new linker. Most of these linkers occur in only one structure, whereas those shared by many are
common QMOF linkers such as oxalate, formate and terephthalate. This balance is desirable, as structures far from known
linker chemistry are less likely to be synthesisable and could indicate that the model has not learned the bonding rules of known linkers.

Despite these familiar linkers, the model rarely copies whole structures. Only 28 of the 322 structures that share a bond graph
with a training structure also match it in atomic positions and cell. We also found six structures
that match QMOF entries outside the training set in the same way. Three of them reproduce experimentally synthesised frameworks
that the model never saw (Table~\ref{tab:si-heldout}).

\subsection{Structural Characteristics}
\label{sec:structure}

\ifdefined\lmTwoColumn\else\lmFigDist\fi

Although nearly all of the generated structures are new, their size, density, pore geometry,
metals and metal nodes closely follow those of the training set (Figure~\ref{fig:dist}). The model therefore generalises
beyond its training structures without drifting from their distribution. The one clear exception is dimensionality,
where the generated structures lean towards layers. Three-dimensional frameworks make up 31.5\% of the
strict-valid structures and two-dimensional layers 35.5\%, against 46.4\% and 22.0\% of the training structures. This imbalance
carries over to the topologies (Figure~\ref{fig:dist}i). Layers adopt two-dimensional nets such as sql, hcb and kgd,
which therefore become more common than in QMOF, whereas three-dimensional nets such as pcu and dia become less common.
To find where the excess of layers originates, we gave stage~2 the compositions and cells of the 3,000 QMOF structures
of Figure~\ref{fig:validity}, so that it generated only the atomic positions (Section~\ref{app:dimensionality}). Even
then, stage~2 produces most of this excess, as it tends to omit the metal--nitrogen bonds and inorganic metal--oxygen
bridges that hold the layers together.

\FloatBarrier
\section{Discussion}

\subsection{Where the Advantage Comes From}
\label{sec:advantage}

The lead over Mofasa does not come from easier compositions. Given the composition and cell of each of the 3,000
Mofasa samples of Figure~\ref{fig:validity}, the final model reaches a strict validity of 54.6\% and a plausibility of
37.1\%, against 27.1\% and 24.1\% for Mofasa's own structures (Table~\ref{tab:si-radar}). The advantage therefore lies
in the structures that stage~2 builds. \ours{}-base owes this lead mainly to bond graphs that survive relaxation, so it begins with the architecture rather than with fine-tuning.

Stage~2 generates the bond graph directly instead of inferring it from the final atomic positions. Whether two atoms are bonded depends on the other bonds of both. For example, a hydrogen
bonds to exactly one atom. When the noise is comparable to bond lengths, a hydrogen can lie within bonding distance of
two atoms at once. A single loop predicts all bonds at the same time, so no prediction can take account of the others,
and both bonds of such a hydrogen can appear likely. Each further loop receives the bonds proposed by the previous loop
as input. The network can then see that the hydrogen already has a partner and drop the second bond. This feedback
resembles recycling in AlphaFold2, which refines a structure prediction by feeding it back into the network
\cite{jumper2021alphafold}.

Probes of the final model on held-out QMOF structures with added noise show this refinement at work
(Table~\ref{tab:si-loopprobe}). At $\sigma = 1$\,\AA{} the wrong bonds fall from 15.7 to 3.1 per 100 bonds over the
four loops, against 13.7 when the network runs a single loop. The loops act mainly between about 0.7 and 1.5\,\AA. At
lower noise the geometry already fixes the bonds, and at higher noise too little of the structure remains to infer
them.
The effect carries over to the generated structures. Trained and sampled with a single loop, a stage-2 model of the
final layout keeps the bond graph through relaxation in a third of its samples instead of more than half, and its
strict validity falls by almost half (Table~\ref{tab:si-loops}).

Four loops take more than three times as long as one, but this extra computation does not explain their gain. At equal
sampling time, the final model reaches a strict validity of only 33.8\% with a single loop and more sampling steps,
against 50.6\% with four loops (Table~\ref{tab:si-loops}). Each sampling step starts from a new noisy input, whereas the
loops refine one estimate at a fixed noise level. Looped image diffusion likewise gains more from loops than from steps
\cite{chng2026loopeddit}. The gain from the loops also grows with cell size. A structure keeps its graph only if every
bond survives, so a lower error rate per bond matters most where bonds are many. The loops raise strict validity by
about half in cells of up to 50 atoms and more than triple it above 150 atoms (Table~\ref{tab:si-loopsamples}). The lead
over Mofasa grows in the same way, from less than twofold at all sizes to more than threefold above 150 atoms (47.9\%
against 14.3\%, Figure~\ref{fig:validity}b), even though Mofasa's samples in this range have at most 170 atoms and ours
up to 500. The loops thus help most where frameworks are largest and hardest to build.

\subsection{Where Chemistry Is Lost}
\label{sec:chemloss}

\newcommand{\lmFigOracles}{%
\begin{figure}[t]
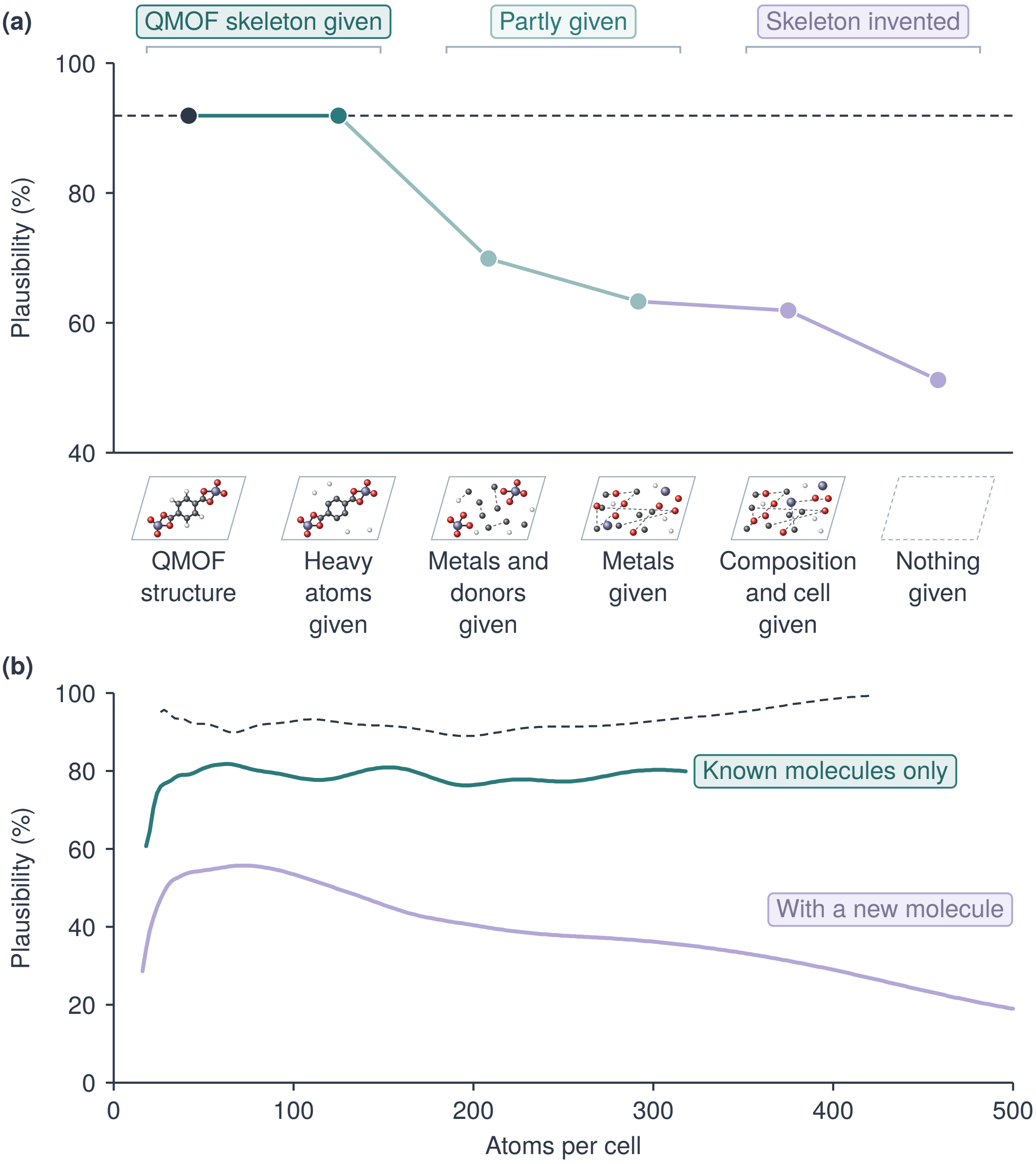

\centering
\lmColFit{fig_oracles}
\caption{\textbf{Chemistry is lost when the skeleton is invented.} (a) Plausible share of relaxed-valid samples. Structure drawings
show what the final model is given, and nothing given is end-to-end generation, as in Figure~\ref{fig:validity}. (b) Smoothed plausible
share of relaxed-valid database structures by atoms per cell, for structures built only from known molecules and for
those with a new molecule. Each curve ends where fewer than 40 structures support it, and structures with a periodic
organic chain are left out. Dashed lines show the plausibility of the QMOF
structures, overall in (a) and by atoms per cell in (b).}
\label{fig:oracles}
\end{figure}}
\ifdefined\lmTwoColumn\else\lmFigOracles\fi

The architecture keeps more bonds intact, but the largest remaining gap to QMOF structures lies in chemistry. To find where the chemistry is lost, we gave the final model fewer and fewer details of the
3,000 QMOF structures of Figure~\ref{fig:validity}, starting from the complete structure and ending with nothing
(Figure~\ref{fig:oracles}a). Whether the model starts from a noised QMOF structure or regenerates all its hydrogens around its heavy atoms (all
atoms other than hydrogen), the result is as plausible as the QMOF structure itself (Table~\ref{tab:si-oracles}). Plausibility
drops as soon as the model must build part of the skeleton (the heavy atoms and their positions) itself. Conversely, regenerating
the hydrogens around skeletons that \ours generated leaves their plausibility almost unchanged. The chemistry is
therefore decided in the skeleton, not in the hydrogens.

To test whether the difficulty lies in the coordination of the metals, we also gave the model the real metals, either
alone or with the donor atoms bonded to them. Given only the metals, the model generates no more plausible structures
than from the composition and cell, as it rarely rebuilds their real coordination. Adding the donor atoms recovers about
a quarter of the fall from the heavy atoms to the composition and cell (Section~\ref{app:metric-details}). The coordination of the metals is therefore part of the
difficulty, but most of the chemistry is lost beyond the first coordination shell, in the linkers.

\ifdefined\lmTwoColumn\lmFigOracles\fi

This loss comes mainly from two kinds of failure (Table~\ref{tab:si-plausible}). Some structures contain a molecule or
ion with no closed-shell Lewis structure at usual formal charges, and in others the charges of the molecules and ions do
not balance those of the metals. Most organic molecules that \ours generates do not occur in the training set
(Section~\ref{app:metric-details}), and these new molecules lack a closed-shell Lewis structure several times as often
as the new molecules in QMOF structures. Apart from the smallest cells, structures built only from known molecules are
about equally plausible at every size they reach, whereas those with a new molecule become less plausible as they grow
(Figure~\ref{fig:oracles}b). Nearly every large cell contains a new molecule, which explains the lower plausibility of
large structures (Figure~\ref{fig:validity}b).

The errors behind both failures are usually small. A typical failing molecule has a single atom outside the usual
valence states and gains a closed-shell Lewis structure when one hydrogen is added. Many unbalanced structures would
likewise balance if one or two hydrogens moved. The hydrogens are a symptom rather
than the cause, since the skeleton sets how many each atom carries. However, neither failure can be detected bond by
bond. Whether a molecule has a closed-shell Lewis structure depends on the bond orders of all its
atoms, and charge balance links every molecule to the metals of the cell. A QMOF skeleton already satisfies both
conditions, so the model keeps the chemistry when the skeleton is given and loses it when it must invent one. The loops
let bonds that share an atom inform each other, but they do not enforce conditions that span a whole molecule.

\section{Conclusion and Future Outlook}
\label{sec:conclusion}

We introduced \ours, a two-stage all-atom generative model for MOFs whose second stage loops a weight-tied network
over the atoms and an explicit bond graph, so that coupled bonding decisions inform each other within each sampling
step. Across 300,000 distinct unconditional samples of up to 500 atoms, 50.3\% are strict-valid and 37.0\% are
chemically plausible, and strict validity remains 47.4\% above 150 atoms. \ours nearly doubles the strict validity of
Mofasa, and its lead grows to more than threefold above 150 atoms.

These results offer a broader insight for crystal generation. When validity rests on many coupled bonds, generating
the bonds explicitly and refining them over several loops at a fixed noise level makes them consistent in a way that
more sampling steps do not. The benefit grows with the number of bonds and is therefore largest in the large unit
cells where the validity of existing generators falls. Neither the looped network nor the sampler is specific to MOFs,
and only the training data and the checks would need to change to apply them to covalent organic frameworks (COFs),
zeolites or molecular crystals.

Consistent bonds, however, do not yet guarantee sound chemistry, which remains the main limitation of \ours. About half of the
relaxed-valid samples are chemically plausible, against 91.9\% of QMOF structures, and the chemistry is lost when the
model must invent the skeleton, mostly in the linkers. Most failures come from a molecule without a closed-shell Lewis structure or from
molecular charges that do not balance those of the metals, usually because of a single atom or one or two misplaced
hydrogens. Both conditions span a whole molecule or the whole cell, whereas the loops coordinate only bonds that share
an atom. The loops could therefore carry the electron count of each molecule and the net charge of the cell, and
revise a skeleton that cannot meet these conditions while it is still being decided. Since the linkers are organic
molecules, pretraining on large molecular datasets could also teach the model their bonding rules before it learns to
build frameworks from them.

By making the many coupled bonds of a large framework agree, \ours removes a central obstacle to all-atom MOF generation, and making the chemistry as reliable as the bonding is now the main step towards generating frameworks that can be made.

\section*{Supporting Information}
The Supporting Information details the selection of the model and sampler settings, the effects of the loops and of
fine-tuning, the validity and plausibility results, the dimensionality shift, the \ours database and the novelty
analysis.

\section*{Data and Software Availability}
{\emergencystretch=1.5em
The code that trains the models and generates and evaluates structures is available at
\lmIconUrl{\lmLogoGithub}{https://github.com/fengxuyy/LoopMOF} under the MIT licence, and the model files of \ours{}-base and
\ours{}-finetuned are on Hugging Face at \lmIconUrl{\lmLogoHuggingFace}{https://huggingface.co/fengxuyy/LoopMOF}. The supplementary data on Zenodo at
\lmIconUrl{\lmLogoZenodo}{https://doi.org/10.5281/zenodo.24802722} contain every trained model, the \ours database of 300,000 generated structures, the QMOF
structures and split used for training, the fine-tuning data, the data of every experiment and the code that
reproduces the experiments, tables and figures. The database can also be browsed at \lmIconUrl{\lmLogoLoopMOF}{https://loopmof.com}.\par}

\section*{Acknowledgements}
J.D.E. is the recipient of an Australian Research Council Discovery Early Career Award (project number DE220100163) funded by the Australian Government. The Phoenix HPC service at Adelaide University is acknowledged for providing high-performance computing resources. This research was supported by the Australian Government's National Collaborative Research Infrastructure Strategy (NCRIS), with access to computational resources provided by Pawsey Supercomputing Research Centre through the National Computational Merit Allocation Scheme.

\section*{Author Contributions}
J.D.E. supervised the research, provided scientific guidance and ideas that informed its development, and critically
reviewed and edited the manuscript. F.Y. conceptualised the architecture, developed the methodology and software,
performed the experiments and analyses, and wrote the manuscript.

\section*{Conflict of Interest}
The authors declare no competing financial interests.

\bibliographystyle{nature}
\bibliography{refs}

\end{document}

%% file: preamble.tex
\usepackage[margin=1in]{geometry}
\usepackage[T1]{fontenc}
\usepackage[utf8]{inputenc}
\usepackage{amsmath,amssymb}
\usepackage{graphicx}
\usepackage{booktabs}
\usepackage{tabularx}
\usepackage{longtable}
\usepackage{xltabular}
\usepackage{multirow}
\usepackage{array}
\usepackage[table]{xcolor}
\usepackage{caption}
\usepackage{subcaption}
\usepackage{enumitem}
\usepackage{microtype}
\usepackage{xspace}
\usepackage{float}
\usepackage{placeins}
\usepackage{tikz}
\usetikzlibrary{arrows.meta,bending,positioning,calc,decorations.pathreplacing,shadows}
\usepackage{pgfplots}
\pgfplotsset{compat=1.18}
\usepackage{authblk}
\usepackage{xr-hyper}
\usepackage[colorlinks=true,linkcolor=blue,citecolor=blue,urlcolor=blue]{hyperref}

\usepackage{environ}
\makeatletter
\newcommand*{\lm@depends}[1]{\typeout{(#1)}\@addtofilelist{#1}\IfFileExists{#1}{}{\typeout{No file #1.}}}
\newcommand*{\lmExternalDocument}[1]{\externaldocument[][nocite]{#1}\lm@depends{#1.tex}\lm@depends{#1.aux}}
\newsavebox\lm@figbox
\newcommand*{\lmFigureSize}[3]{\expandafter\def\csname lm@size@#1\endcsname{{#2}{#3}}}
\newcommand*{\lm@near}[2]{\ifdim\dimexpr#1-(#2)\relax<0.01pt \ifdim\dimexpr#2-(#1)\relax<0.01pt }
\newcommand*{\lm@setsize}[2]{%
  \lm@near{\wd\lm@figbox}{#1}\lm@near{\ht\lm@figbox}{#2}\wd\lm@figbox=#1\relax\ht\lm@figbox=#2\relax\fi\fi\fi\fi}
\newcommand*{\lm@drawing}{%
  \sbox\lm@figbox{\includegraphics{figures/\lm@name-drawing.pdf}}\dp\lm@figbox=0pt
  \ifcsname lm@size@\lm@name\endcsname
    \expandafter\expandafter\expandafter\lm@setsize\csname lm@size@\lm@name\endcsname
  \fi
  \usebox\lm@figbox}
\newcommand*{\lmFigure}[1]{%
  \edef\lm@name{#1\ifdefined\lmTwoColumn-twocol\fi}%
  \IfFileExists{figures/\lm@name-drawing.pdf}%
    {{\schematicfont\RenewEnviron{tikzpicture}[1][]{\lm@drawing}[]\input{figures/#1.tex}}}%
    {{\schematicfont\input{figures/#1.tex}}}}
\IfFileExists{figures/figure_sizes.tex}{\input{figures/figure_sizes.tex}}{}
\newcommand*{\lmFigureColumn}[1]{%
  \IfFileExists{figures/#1-twocol.pdf}{\includegraphics[width=\columnwidth]{figures/#1-twocol.pdf}}%
    {\resizebox{\columnwidth}{!}{{\schematicfont\input{figures/#1.tex}}}}}
\makeatother

\newcommand{\ours}{\textsc{LoopMOF}\xspace}
\newcommand{\A}{\,\text{\AA}\xspace}
\setlist{itemsep=2pt,topsep=3pt}
\makeatletter\def\qhv@scale{0.94}\makeatother
\newcommand{\schematicfont}{\renewcommand{\sfdefault}{qhv}}

\newcommand{\papertitle}{\ours: Looped Diffusion for\\All-Atom Generation of Metal--Organic Frameworks}
\author[1]{Fengxu Yang}
\author[1]{Jack D. Evans$^{*}$}
\affil[1]{School of Physics, Chemistry and Earth Sciences, Adelaide University, City East Campus, Adelaide, 5005, South Australia, Australia}
\date{\normalsize$^{*}$Corresponding author: \href{mailto:j.evans@adelaide.edu.au}{j.evans@adelaide.edu.au}}

%% file: figures/figure_sizes.tex
% The exact width and height of each figure PDF, which is the size of the drawing it replaces
% (a PDF stores its size rounded to 0.001 pt). Written with the PDFs.
\lmFigureSize{fig_architecture}{464.2798pt}{241.89832pt}
\lmFigureSize{fig_pass}{252.44084pt}{354.50531pt}
\lmFigureSize{fig_sampling}{415.21527pt}{375.42741pt}
\lmFigureSize{fig_radar}{304.87306pt}{381.6895pt}
\lmFigureSize{fig_dist}{450.65555pt}{358.19849pt}
\lmFigureSize{fig_oracles}{395.49915pt}{442.29262pt}
\lmFigureSize{fig_si_fate}{380.82338pt}{189.89262pt}
\lmFigureSize{fig_si_loops}{417.57172pt}{187.93285pt}
\lmFigureSize{fig_architecture-twocol}{464.2798pt}{241.89832pt}
\lmFigureSize{fig_dist-twocol}{449.01678pt}{355.25755pt}

%% file: figures/fig_architecture.tex
% Figure 1 (fig:arch): architecture of LoopMOF.
\definecolor{lmTeal}{HTML}{2C7A7B}
\definecolor{lmPurple}{HTML}{B3A7D6}
\definecolor{lmPurpleFill}{HTML}{E5E2F5}
\definecolor{lmBlue}{HTML}{2B6CB0}
\definecolor{lmOrange}{HTML}{DD6B20}
\definecolor{lmInk}{HTML}{2D3748}
\definecolor{lmMuted}{HTML}{718096}
\definecolor{lmFrame}{HTML}{A0AEC0}
\definecolor{lmChip}{HTML}{EDF2F7}
\definecolor{lmZn}{HTML}{7D80B0}
\definecolor{lmO}{HTML}{E8302A}
\definecolor{lmC}{HTML}{5F6368}
\definecolor{lmH}{HTML}{FFFFFF}
\definecolor{lmWrong}{HTML}{B83280}
\colorlet{lmZoom}{lmInk!4}
\def\lmAtoms{r0/1.058/0.602/-0.028/0.056/C/3.0pt, r1/0.918/0.680/-0.025/-0.035/C/3.0pt,
  r2/0.781/0.598/-0.102/-0.023/C/3.0pt, r3/0.782/0.438/0.122/0.047/C/3.0pt, r4/0.922/0.360/0.114/0.027/C/3.0pt,
  r5/1.059/0.442/0.043/0.020/C/3.0pt, h1/0.917/0.805/-0.183/0.094/H/2.3pt, h2/0.672/0.660/0.056/0.055/H/2.3pt,
  h4/0.923/0.235/-0.186/-0.150/H/2.3pt, h5/1.168/0.380/-0.098/-0.052/H/2.3pt, kb/1.187/0.678/0.034/-0.005/C/3.0pt,
  ob1/1.204/0.805/0.057/-0.071/O/3.3pt, ob2/1.306/0.633/0.034/0.043/O/3.3pt, zb/1.402/0.806/-0.073/0.150/Zn/4.4pt,
  ka/0.653/0.362/0.061/0.132/C/3.0pt, oa1/0.534/0.407/-0.068/-0.081/O/3.3pt, oa2/0.636/0.235/-0.038/-0.012/O/3.3pt,
  za/0.438/0.234/0.070/0.027/Zn/4.4pt, xa1/0.318/0.330/0.090/-0.060/O/3.3pt, xa2/0.430/0.095/-0.050/0.060/O/3.3pt,
  xb1/1.540/0.770/-0.070/-0.090/O/3.3pt, xb2/1.430/0.950/0.060/-0.050/O/3.3pt}
\def\lmBonds{r0/r1, r1/r2, r2/r3, r3/r4, r4/r5, r5/r0, r1/h1, r2/h2, r4/h4, r5/h5, r0/kb, r3/ka, ka/oa1, ka/oa2,
  kb/ob1, kb/ob2, oa1/za, oa2/za, ob1/zb, ob2/zb, za/xa1, za/xa2, zb/xb1, zb/xb2}
\def\lmNoisy{r0/r1, r2/h2, kb/ob2, za/oa2, r4/oa2, h1/ob1, r5/xb1, r3/ka, xa1/oa1}
\def\lmNone{none}
\newcommand{\lmMotif}[6]{%
  \begin{scope}[shift={#1}, scale=#2]
    \draw[lmFrame, line width=0.45pt, fill=white] (0,0) -- (1.6,0) -- (1.9,1.05) -- (0.3,1.05) -- cycle;
    \foreach \n/\x/\y/\dx/\dy/\e/\d in \lmAtoms {\coordinate (lm\n) at ({\x+#3*\dx}, {\y+#3*\dy});}
    \ifnum#5=1
      \foreach \a/\b in \lmNoisy {\draw[lmInk!75, line width=0.4pt, dash pattern=on 1.1pt off 0.9pt] (lm\a) -- (lm\b);}
    \else
      \foreach \a/\b in \lmBonds {\draw[lmInk, line width=#2*0.75pt, line cap=round, draw opacity=#4] (lm\a) -- (lm\b);}
    \fi
    \edef\lmTmp{#6}\ifx\lmTmp\lmNone\else
      \foreach \a/\b in \lmTmp {\draw[lmWrong, line width=#2*0.85pt, dash pattern=on 1.3pt off 0.9pt] (lm\a) -- (lm\b);}
    \fi
    \foreach \n/\x/\y/\dx/\dy/\e/\d in \lmAtoms {\node[circle, inner sep=0pt, minimum size=#2*\d, shading=ball,
      ball color=lm\e] at (lm\n) {};}
  \end{scope}}
\def\lmBondsPA{r0/r1, r1/r2, r2/r3, r3/r4, r4/r5, r5/r0, r1/h1, r5/h5, r3/ka, ka/oa1, kb/ob1, kb/ob2, oa2/za, ob1/zb, ob2/zb, za/xa1, za/xa2, zb/xb1}
\def\lmBondsPB{r0/r1, r1/r2, r2/r3, r3/r4, r4/r5, r5/r0, r1/h1, r5/h5, r0/kb, r3/ka, ka/oa1, ka/oa2, kb/ob1, kb/ob2, oa2/za, ob1/zb, ob2/zb, za/xa1, za/xa2, zb/xb1, zb/xb2}
\def\lmBondsPC{r0/r1, r1/r2, r2/r3, r3/r4, r4/r5, r5/r0, r1/h1, r5/h5, r0/kb, r3/ka, ka/oa1, ka/oa2, kb/ob1, kb/ob2, oa1/za, oa2/za, ob1/zb, ob2/zb, za/xa1, za/xa2, zb/xb1, zb/xb2}
\def\lmBondsPD{r0/r1, r1/r2, r2/r3, r3/r4, r4/r5, r5/r0, r1/h1, r2/h2, r5/h5, r0/kb, r3/ka, ka/oa1, ka/oa2, kb/ob1, kb/ob2, oa1/za, oa2/za, ob1/zb, ob2/zb, za/xa1, za/xa2, zb/xb1, zb/xb2}
\def\lmBondsPE{r0/r1, r1/r2, r2/r3, r3/r4, r4/r5, r5/r0, r1/h1, r2/h2, r4/h4, r5/h5, r0/kb, r3/ka, ka/oa1, ka/oa2, kb/ob1, kb/ob2, oa1/za, oa2/za, ob1/zb, ob2/zb, za/xa1, za/xa2, zb/xb1, zb/xb2}
\newcommand{\lmMotifP}[6]{%
  \begin{scope}[shift={#1}, scale=#2]
    \draw[lmFrame, line width=0.45pt, fill=white] (0,0) -- (1.6,0) -- (1.9,1.05) -- (0.3,1.05) -- cycle;
    \foreach \n/\x/\y/\dx/\dy/\e/\d in \lmAtoms {\coordinate (lm\n) at ({\x+#3*\dx}, {\y+#3*\dy});}
    \edef\lmTmp{#6}\ifx\lmTmp\lmNone\else
      \foreach \a/\b in \lmTmp {\draw[lmTeal, line width=#2*5pt, draw opacity=0.38, line cap=round] (lm\a) -- (lm\b);}
    \fi
    \edef\lmTmpB{#4}\foreach \a/\b in \lmTmpB {\draw[lmInk, line width=#2*0.75pt, line cap=round] (lm\a) -- (lm\b);}
    \edef\lmTmp{#5}\ifx\lmTmp\lmNone\else
      \foreach \a/\b in \lmTmp {\draw[lmWrong, line width=#2*0.85pt, dash pattern=on 1.3pt off 0.9pt] (lm\a) -- (lm\b);}
    \fi
    \foreach \n/\x/\y/\dx/\dy/\e/\d in \lmAtoms {\node[circle, inner sep=0pt, minimum size=#2*\d, shading=ball,
      ball color=lm\e] at (lm\n) {};}
  \end{scope}}
\def\lmRand{r0/0.624/0.232/C/3.0pt, r1/1.055/0.166/C/3.0pt, r2/0.967/0.412/C/3.0pt, r3/0.344/0.531/C/3.0pt,
  r4/0.260/0.181/C/3.0pt, r5/0.925/0.800/C/3.0pt, h1/1.233/0.901/H/2.3pt, h2/1.497/0.144/H/2.3pt, h4/1.393/0.348/H/2.3pt,
  h5/0.530/0.594/H/2.3pt, kb/1.181/0.464/C/3.0pt, ob1/0.715/0.597/O/3.3pt, ob2/1.403/0.692/O/3.3pt,
  zb/1.525/0.899/Zn/4.4pt, ka/0.407/0.750/C/3.0pt, oa1/0.379/0.313/O/3.3pt, oa2/1.619/0.685/O/3.3pt,
  za/1.000/0.624/Zn/4.4pt, xa1/0.572/0.397/O/3.3pt, xa2/1.565/0.481/O/3.3pt, xb1/0.577/0.768/O/3.3pt,
  xb2/0.867/0.121/O/3.3pt}
\def\lmRandBonds{r0/xa2, r1/za, r3/oa1, r3/xa2, r4/r5, r4/oa1, r5/ka, kb/xb2, oa2/za}
\newcommand{\lmRandom}[2]{%
  \begin{scope}[shift={#1}, scale=#2]
    \draw[lmFrame, line width=0.45pt, fill=white] (0,0) -- (1.6,0) -- (1.9,1.05) -- (0.3,1.05) -- cycle;
    \foreach \n/\x/\y/\e/\d in \lmRand {\coordinate (lr\n) at (\x, \y);}
    \foreach \a/\b in \lmRandBonds {\draw[lmInk!75, line width=0.4pt, dash pattern=on 1.1pt off 0.9pt] (lr\a) -- (lr\b);}
    \foreach \n/\x/\y/\e/\d in \lmRand {\node[circle, inner sep=0pt, minimum size=#2*\d, shading=ball, ball color=lm\e]
      at (lr\n) {};}
  \end{scope}}
\resizebox{\textwidth}{!}{%
\begin{tikzpicture}[x=1cm, y=1cm, font=\sffamily\footnotesize, >={Stealth[length=1.7mm, width=1.35mm]},
  title/.style={font=\sffamily\footnotesize, anchor=north west, inner sep=0pt, text=black},
  chip/.style={draw=lmFrame, line width=0.4pt, rounded corners=1.5pt, minimum height=0.5cm, inner sep=2.2pt,
               font=\sffamily\footnotesize, text=lmInk},
  box/.style={draw=lmFrame, line width=0.5pt, rounded corners=3pt, fill=white, align=center,
              font=\sffamily\scriptsize, text=lmInk, inner sep=3pt},
  lbl/.style={font=\sffamily\scriptsize, text=lmInk, align=center, inner sep=1pt},
  small/.style={font=\sffamily\tiny, text=lmMuted, align=center, inner sep=1pt},
  glab/.style={font=\sffamily\tiny, text=lmInk, anchor=north, inner sep=1pt, text height=1.5ex, text depth=0.25ex},
  flow/.style={->, line width=0.7pt, draw=lmInk},
  est/.style={->, line width=0.85pt, draw=lmTeal},
  cont/.style={draw=lmInk!45, line width=0.6pt, rounded corners=3pt, fill=lmChip},
  tcont/.style={draw=lmTeal, line width=0.75pt, rounded corners=3pt, fill=lmTeal!8},
  pcont/.style={draw=lmPurple, line width=0.6pt, rounded corners=3pt, fill=lmPurpleFill, draw opacity=0.6, fill opacity=0.6},
  lay/.style={draw=lmInk!60, line width=0.45pt, rounded corners=1.2pt, fill=white, font=\sffamily\tiny, text=lmInk,
              inner sep=0pt, minimum height=0.34cm},
  tlay/.style={lay, draw=lmTeal, text=lmTeal!70!black},
  stack2/.style={copy shadow={shadow xshift=0.8pt, shadow yshift=0.8pt}},
  stack3/.style={double copy shadow={shadow xshift=0.8pt, shadow yshift=0.8pt}},
  stack4/.style={copy shadow={shadow xshift=2.4pt, shadow yshift=2.4pt},
                double copy shadow={shadow xshift=0.8pt, shadow yshift=0.8pt}},
  hdr/.style={font=\sffamily\tiny, inner sep=0pt, anchor=north},
  trk/.style={->, line width=0.55pt, draw=lmInk, >={Stealth[length=1.2mm, width=1mm]}},
  xtrk/.style={->, line width=0.4pt, draw=lmInk!65, >={Stealth[length=0.9mm, width=0.8mm]}},
  txtrk/.style={xtrk, draw=lmTeal!80},
  call/.style={draw=lmInk!55, line width=0.6pt, rounded corners=2pt, fill=lmChip, minimum width=1.0cm,
               minimum height=0.5cm, font=\sffamily\tiny, text=lmInk, align=center, inner sep=0pt},
  draft/.style={->, line width=0.5pt, draw=lmInk!60, dash pattern=on 1.6pt off 1.1pt,
                >={Stealth[length=1mm, width=0.9mm]}}]

\node[title] at (0, 0) {\textbf{(a)}\, Stage 1: composition, atom count and cell};
\begin{scope}[yshift=-0.9cm, node distance=0.03cm and 0.03cm]
  \node[chip, fill=white, anchor=west] (t0) at (0.15, 0) {\textsc{bos}};
  \node[chip, fill=lmChip, right=0.08 of t0] (t1) {Zn};
  \node[chip, fill=white, right=of t1] (t2) {8};
  \node[chip, fill=lmChip, right=0.08 of t2] (t3) {O};
  \node[chip, fill=white, right=of t3] (t4) {26};
  \node[chip, fill=lmChip, right=0.08 of t4] (t5) {C};
  \node[chip, fill=white, right=of t5] (t6) {48};
  \node[chip, fill=lmChip, right=0.08 of t6] (t7) {H};
  \node[chip, fill=white, right=of t7] (t8) {24};
  \node[chip, fill=white, right=0.08 of t8] (t9) {\textsc{sep}};
  \node[chip, fill=lmInk!14, right=0.08 of t9] (t10) {41.7\,\AA$^3$};
  \node[chip, fill=lmChip, right=0.08 of t10] (t11) {18.4};
  \node[chip, fill=lmChip, right=of t11] (t12) {18.4};
  \node[chip, fill=lmChip, right=of t12] (t13) {18.4};
  \node[chip, fill=white, right=0.08 of t13] (t14) {60$^\circ$};
  \node[chip, fill=white, right=of t14] (t15) {60$^\circ$};
  \node[chip, fill=white, right=of t15] (t16) {60$^\circ$};
  \node[chip, fill=white, right=0.08 of t16] (t17) {\textsc{eos}};
  \draw[->, line width=0.5pt, draw=lmMuted] ([yshift=2.5pt]t0.north west) -- ([yshift=2.5pt]t17.north east);
  \foreach \a/\b/\t in {t1/t8/composition, t10/t10/{volume $V$}, t11/t13/{lengths (\AA)}, t14/t16/angles} {
    \draw[lmFrame, line width=0.4pt] ([yshift=-1.5pt]\a.south west) -- ++(0, -2pt) -| ([yshift=-1.5pt]\b.south east);
    \node[glab] at ($([yshift=-3pt]\a.south west)!0.5!([yshift=-3pt]\b.south east)$) {\t};
  }
  \node[box, anchor=east] (dec) at (16.3, 0) {$N = 106$: Zn$_8$O$_{26}$C$_{48}$H$_{24}$\\ Niggli cell of volume $N V$};
  \draw[flow] (t17) -- node[above=0pt, small] {decode} (dec);
\end{scope}

\begin{scope}[yshift=-0.1cm]
\node[title] at (0, -1.75) {\textbf{(b)}\, Stage 2: the sampling steps (top) and the weight-tied loops inside one step (bottom)};
\draw[lmFrame, line width=0.5pt, fill=lmZoom, rounded corners=4pt] (0, -3.75) rectangle (16.3, -8.4);
\fill[lmZoom] (7.5, -3.083) -- (8.8, -3.083) -- (9.25, -3.77) -- (7.05, -3.77) -- cycle;
\draw[lmFrame, line width=0.5pt] (7.5, -3.083) -- (7.05, -3.75) (8.8, -3.083) -- (9.25, -3.75);
\lmRandom{(0.0, -3.1)}{0.62}
\lmMotif{(2.964, -3.1)}{0.62}{1.65}{1}{1}{none}
\lmMotif{(5.929, -3.1)}{0.62}{1.25}{1}{1}{none}
\lmMotif{(9.193, -3.1)}{0.62}{1.21}{1}{1}{none}
\lmMotif{(12.158, -3.1)}{0.62}{0.38}{0.85}{0}{none}
\lmMotif{(15.122, -3.1)}{0.62}{0.0}{1.0}{0}{none}
\foreach \x/\t in {3.553/{$\sigma = 2$\,\AA}, 6.518/{$\sigma = 1$\,\AA}, 9.782/{$\sigma = 0.97$\,\AA},
                   12.747/{$\sigma = 0.3$\,\AA}}
  \node[small, text=lmInk, anchor=north] at (\x, -3.13) {\t};
\node[small, text=lmInk, anchor=north west] at (0.0, -3.13) {$\sigma = 8.5$\,\AA};
\node[small, text=lmInk, anchor=north east] at (16.3, -3.13) {$\sigma = 0.03$\,\AA};
\foreach \x/\n in {2.071/Ca, 5.036/Cb, 11.264/Cc, 14.229/Cd}
  \node[call, stack3] (\n) at (\x, -2.775) {Steps};
\node[call, minimum width=1.3cm, minimum height=0.62cm, line width=0.9pt, draw=lmInk, fill=lmZoom,
      font=\sffamily\scriptsize] (C1) at (8.15, -2.775) {One step};
\foreach \a/\b in {1.12/1.571, 2.571/3.057, 4.084/4.536, 5.536/6.022, 7.049/7.5, 8.8/9.286, 10.313/10.764,
                   11.764/12.251, 13.278/13.729, 14.729/15.215}
  \draw[trk] (\a, -2.775) -- (\b, -2.775);
\foreach \a/\b/\ya/\yb in {2.071/5.036/-2.525/-2.525, 5.036/8.15/-2.525/-2.465, 8.15/11.264/-2.465/-2.525,
                           11.264/14.229/-2.525/-2.525}
  \draw[draft] ({\a+0.15}, \ya) |- ({\b-0.15}, -2.33) -- ({\b-0.15}, \yb);
\begin{scope}[yshift=-1.85cm]
\lmMotif{(0.2, -4.8)}{0.74}{1.25}{1}{1}{none}
\node[lbl, anchor=base] at (0.92, -3.719) {$\mathbf{x}_\sigma, \mathbf{e}_\sigma$};
\draw[pcont] (1.75, -3.58) rectangle (4.4, -4.94);
\node[hdr, text=lmPurple!70!black] at (3.075, -3.62) {Head};
\node[lay, draw=lmPurple, draw opacity=0.6, minimum width=1.22cm] (emb) at (2.46, -4.08) {Token embed};
\node[lay, draw=lmPurple, draw opacity=0.6, minimum width=1.22cm] (pemb) at (2.46, -4.68) {Pair embed};
\node[lay, draw=lmPurple, draw opacity=0.6, minimum width=0.98cm] (hb) at (3.78, -4.08) {Block};
\draw[trk] (1.62, -4.08) -- (emb);
\draw[trk] (1.62, -4.68) -- (pemb);
\draw[trk] (emb) -- (hb);
\draw[xtrk] (3.78, -4.68) -- (hb.south);
\foreach \k/\c in {1/5.475, 2/7.325, 3/9.175, 4/11.025} {
  \draw[tcont] ({\c-0.775}, -3.58) rectangle ({\c+0.775}, -4.94);
  \node[hdr, text=lmTeal] at (\c, -3.62) {Loop \k};
  \node[tlay, stack4, minimum width=1.2cm] (B\k) at (\c, -4.08) {Block $\times$4};
  \node[tlay, minimum width=1.2cm] (Z\k) at (\c, -4.68) {Pair block};
  \draw[txtrk] ({\c-0.3}, -4.25) -- ({\c-0.3}, -4.51);
  \draw[txtrk] ({\c+0.3}, -4.51) -- ({\c+0.3}, -4.25);
}
\draw[trk] (hb.east) -- (B1.west);
\draw[trk] (pemb.east) -- (Z1.west);
\foreach \a/\b in {1/2, 2/3, 3/4} {
  \draw[trk] ([xshift=0.085cm]B\a.east) -- (B\b.west);
  \draw[trk] (Z\a.east) -- (Z\b.west);
}
\node[small, text=lmInk, anchor=south] at (4.55, -4.07) {$\mathbf{h}$};
\node[small, text=lmInk, anchor=north] at (4.55, -4.69) {$\mathbf{z}$};
\draw[pcont] (12.1, -3.58) rectangle (14.3, -4.94);
\node[hdr, text=lmPurple!70!black] at (13.2, -3.62) {Tail};
\node[lay, draw=lmPurple, draw opacity=0.6, minimum width=0.98cm] (tb) at (12.68, -4.08) {Block};
\node[tlay, minimum width=0.82cm, minimum height=0.94cm] (ro) at (13.78, -4.38) {Readout};
\draw[trk] ([xshift=0.085cm]B4.east) -- (tb.west);
\draw[trk] (tb.east) -- (ro.west |- tb.east);
\draw[trk] (Z4.east) -- (ro.west |- Z4.east);
\draw[xtrk] (12.68, -4.68) -- (tb.south);
\lmMotif{(14.35, -4.8)}{0.8}{0.31}{1.0}{0}{h1/ob1}
\node[circle, draw=lmTeal, line width=0.5pt, fill=white, inner sep=0.4pt, font=\sffamily\tiny, text=lmTeal,
      anchor=south] (Cout) at (15.852, -3.926) {$\ell_{\mathrm{out}}$};
\node[lbl, anchor=east] at ([xshift=-1pt]Cout.west) {$\hat{\mathbf{y}}, \hat{\mathbf{e}}$};
\draw[trk] (ro.east) -- (14.44, -4.38);
\foreach \k/\x/\s/\B/\w/\g in {0/3.125/0.42/\lmBondsPA/{h1/ob1, h4/oa2}/none,
    1/5.475/0.377/\lmBondsPB/{h1/ob1, h4/oa2}/{ka/oa2, r0/kb, zb/xb2}, 2/7.325/0.344/\lmBondsPC/{h1/ob1}/{oa1/za, h4/oa2},
    3/9.175/0.323/\lmBondsPD/{h1/ob1}/{r2/h2}, 4/11.025/0.313/\lmBondsPE/{h1/ob1}/{r4/h4}} {
  \lmMotifP{({\x-0.684}, -3.25)}{0.72}{\s}{\B}{\w}{\g}
  \node[minimum width=1.37cm, minimum height=0.76cm, inner sep=0pt] (T\k) at (\x, -2.872) {};
}
\node[small, anchor=south, text=lmTeal] at (3.125, -2.45) {$\mathbf{y}^{(0)}, \hat{\mathbf{e}}^{(0)}$};
\foreach \k/\x in {1/5.475, 2/7.325, 3/9.175, 4/11.025} {
  \node[small, anchor=south, text=lmTeal] (L\k) at ({\x-0.13}, -2.45) {$\tilde{\mathbf{y}}^{(\k)}, \hat{\mathbf{e}}^{(\k)}$};
  \node[circle, draw=lmTeal, line width=0.5pt, fill=white, inner sep=0.4pt, font=\sffamily\tiny, text=lmTeal,
        anchor=west] at ([xshift=1pt]L\k.east) {$\ell_\k$};
  \draw[est] ({\x+0.5}, -3.58) -- ({\x+0.5}, -3.25);
}
\draw[est] (2.6, -3.25) -- (2.6, -3.58);
\foreach \a/\xb in {0/5.475, 1/7.325, 2/9.175, 3/11.025} \draw[est] (T\a.east) to[out=0, in=90] ({\xb-0.52}, -3.58);
\draw[est] (T4.east) to[out=0, in=90] (12.55, -3.58);
\draw[line width=0.5pt, draw=lmMuted] (0.92, -4.81) -- (0.92, -5.25) -- (12.68, -5.25);
\foreach \x in {5.475, 7.325, 9.175, 11.025, 12.68}
  \draw[->, line width=0.5pt, draw=lmMuted, >={Stealth[length=1mm, width=0.9mm]}] (\x, -5.25) -- (\x, -4.95);
\node[small, text=lmInk, anchor=west] at (1.0, -5.1) {$\mathbf{x}_\sigma, \mathbf{e}_\sigma, \sigma$};
\draw[decorate, decoration={brace, mirror, amplitude=4pt}, lmTeal, line width=0.6pt] (4.7, -5.42) -- (11.8, -5.42);
\node[lbl] (leg) at (8.25, -5.77) {weight-tied};
\coordinate (s2) at (5.22, -6.3);
\draw[lmTeal, line width=3.4pt, draw opacity=0.38, line cap=round] ($(s2)+(0.06, 0)$) -- ++(0.28, 0);
\draw[lmInk, line width=0.55pt] (s2) -- ++(0.4, 0);
\node[small, text=lmInk, anchor=west] (k2) at ($(s2)+(0.46, 0)$) {bond changed by this loop};
\coordinate (s3) at ($(k2.east)+(0.4, 0)$);
\draw[lmWrong, line width=0.65pt, dash pattern=on 1.3pt off 0.9pt] (s3) -- ++(0.4, 0);
\node[small, text=lmInk, anchor=west] (k3) at ($(s3)+(0.46, 0)$) {wrong bond};
\coordinate (s5) at ($(k3.east)+(0.4, 0)$);
\node[circle, draw=lmTeal, line width=0.5pt, fill=white, inner sep=0.4pt, font=\sffamily\tiny, text=lmTeal, anchor=west,
  scale=0.7, transform shape] (l5) at (s5) {$\ell_k$};
\node[small, text=lmInk, anchor=west] at ($(l5.east)+(0.06, 0)$) {loss};
\end{scope}
\end{scope}
\end{tikzpicture}}%

%% file: figures/fig_dist.tex
% Figure 5 (fig:dist): distributions of the generated frameworks; values in fig_dist_data.tex.
\definecolor{lmInk}{HTML}{2D3748}
\definecolor{lmMuted}{HTML}{718096}
\definecolor{lmFrame}{HTML}{A0AEC0}
\definecolor{lmTeal}{HTML}{2C7A7B}
\definecolor{lmRef}{HTML}{B3A7D6}
\definecolor{lmRefFill}{HTML}{E5E2F5}
\colorlet{lmTealDark}{lmTeal!55!black}
\input{figures/fig_dist_data.tex}
\def\lmDW{4.5}
\def\lmDH{2.2}
\def\lmDP{5.45}
\def\lmDRowB{-3.97}%
\def\lmDRowC{-7.94}%
\ifdefined\lmTwoColumn%
  \def\lmDAx{0.5pt}\def\lmDTk{2.2pt}\def\lmDTick{\footnotesize}\def\lmDTxt{\footnotesize}\def\lmDBarLw{1.0pt}%
  \def\lmDLegB{4.1}\def\lmDLegC{7.85}\def\lmDLegHalf{5.3}%
  \tikzset{lmDLoop/.style={lmTeal, line width=1.2pt, line join=round},
    lmDReal/.style={lmRef, line width=1.0pt, line join=round},
    lmDRv/.style={lmTealDark, line width=0.9pt, dash pattern=on 2.2pt off 1.4pt, line join=round}}
\else%
  \def\lmDAx{0.8pt}\def\lmDTk{3pt}\def\lmDTick{\small}\def\lmDTxt{\small}\def\lmDBarLw{1.4pt}%
  \def\lmDLegB{4.6}\def\lmDLegC{8.75}\def\lmDLegHalf{5.9}%
  \tikzset{lmDLoop/.style={lmTeal, line width=1.6pt, line join=round},
    lmDReal/.style={lmRef, line width=1.4pt, line join=round},
    lmDRv/.style={lmTealDark, line width=1.2pt, dash pattern=on 2.8pt off 1.8pt, line join=round}}
\fi%
\pgfplotsset{lmcurve/.style={scale only axis, width=\lmDW cm, height=\lmDH cm, anchor=south west, clip=false,
    hide y axis, axis x line*=bottom, ymin=0, enlarge y limits={upper, value=0.06},
    axis line style={lmInk, line width=\lmDAx}, every tick/.style={lmInk, line width=\lmDAx}, major tick length=\lmDTk,
    tick align=outside, tick label style={font=\sffamily\lmDTick, text=lmInk}, typeset ticklabels with strut,
    label style={font=\sffamily\small, text=lmInk}, /pgf/number format/assume math mode=true,
    /pgf/number format/1000 sep={}, xlabel style={at={(axis description cs:0.5,0)}, anchor=base, yshift=-0.92cm}}}
\def\lmDCurve#1#2#3#4{%
  \begin{axis}[lmcurve, #1]
    \addplot[draw=none, fill=lmRefFill] coordinates {#3} \closedcycle;
    \addplot[draw=none, top color=lmTeal!52, bottom color=lmTeal!4, fill opacity=0.72] coordinates {#2} \closedcycle;
    \addplot[lmDReal] coordinates {#3};
    \addplot[lmDRv] coordinates {#4};
    \addplot[lmDLoop] coordinates {#2};
  \end{axis}}
\def\lmDBars#1#2{%
  \begin{axis}[lmcurve, axis on top, enlargelimits=false, ymax=\csname lmDist#2Max\endcsname, xtick style={draw=none}, #1]
    \edef\lmDTmp{\noexpand\fill[lmTeal!8, rounded corners=1.5pt] \csname lmDist#2RvFill\endcsname;
      \noexpand\draw[lmDRv, rounded corners=1.5pt] \csname lmDist#2Rv\endcsname;
      \noexpand\fill[top color=lmRefFill, bottom color=lmRefFill!40, rounded corners=1.5pt] \csname lmDist#2RefFill\endcsname;
      \noexpand\fill[top color=lmTeal!52, bottom color=lmTeal!4, rounded corners=1.5pt] \csname lmDist#2Fill\endcsname;
      \noexpand\draw[lmDLoop, line width=\lmDBarLw, rounded corners=1.5pt] \csname lmDist#2Bars\endcsname;
      \noexpand\draw[lmDReal, rounded corners=1.5pt] \csname lmDist#2Ref\endcsname;}\lmDTmp
  \end{axis}}
\def\lmDLabC{0.92cm}
\begin{tikzpicture}[font=\sffamily\lmDTxt, text=lmInk]
\lmDCurve{at={(0,0)}, xmin=0, xmax=500, xtick={0,100,...,500}, xlabel={Atoms per cell}}{\lmDistAtomsCL}{\lmDistAtomsCQ}{\lmDistAtomsCV}
\lmDCurve{at={(\lmDP cm,0)}, xmin=0, xmax=3, xtick={0,1,2,3}, xlabel={Density (g\,cm\textsuperscript{$-$3})}}%
  {\lmDistDensityCL}{\lmDistDensityCQ}{\lmDistDensityCV}
\lmDCurve{at={(2*\lmDP cm,0)}, xmin=0, xmax=1, xtick={0,0.25,0.5,0.75,1}, xticklabels={0,0.25,0.5,0.75,1},
  xlabel={Void fraction}}{\lmDistVoidCL}{\lmDistVoidCQ}{\lmDistVoidCV}
\lmDCurve{at={(0,\lmDRowB cm)}, xmin=0, xmax=12, xtick={0,3,...,12}, xlabel={Largest cavity diameter (\AA)}}%
  {\lmDistLcdCL}{\lmDistLcdCQ}{\lmDistLcdCV}
\lmDCurve{at={(\lmDP cm,\lmDRowB cm)}, xmin=0, xmax=12, xtick={0,3,...,12}, xlabel={Pore-limiting diameter (\AA)}}%
  {\lmDistPldCL}{\lmDistPldCQ}{\lmDistPldCV}
\lmDBars{at={(2*\lmDP cm,\lmDRowB cm)}, xmin=-0.5, xmax=3.5, xtick={0,...,3}, xticklabels={0D,1D,2D,3D},
  xlabel={Dimensionality}}{Dim}
\lmDBars{at={(0,\lmDRowC cm)}, xmin=-0.5, xmax=5.5, xtick={0,...,5}, xticklabels/.expand once=\lmDistMetals,
  xlabel={Metal}, xlabel style={yshift=0.92cm-\lmDLabC}}{Metal}
\lmDBars{at={(\lmDP cm,\lmDRowC cm)}, xmin=-0.5, xmax=5.5, xtick={0,...,5},
  xticklabels={M\textsubscript{1},Rod,M\textsubscript{2},PW,Layer,M\textsubscript{4}O},
  xticklabel style={font=\sffamily\footnotesize}, xlabel={Metal node}, xlabel style={yshift=0.92cm-\lmDLabC}}{Node}
\lmDBars{at={(2*\lmDP cm,\lmDRowC cm)}, xmin=-0.5, xmax=5.5, xtick={0,...,5}, xticklabels/.expand once=\lmDistTopos,
  xlabel={Topology},
  xlabel style={yshift=0.92cm-\lmDLabC}}{Topo}
\foreach \l/\c/\y in {a/0/{\lmDH+0.25}, b/1/{\lmDH+0.25}, c/2/{\lmDH+0.25}, d/0/{\lmDRowB+\lmDH+0.25},
    e/1/{\lmDRowB+\lmDH+0.25}, f/2/{\lmDRowB+\lmDH+0.25}, g/0/{\lmDRowC+\lmDH+0.25}, h/1/{\lmDRowC+\lmDH+0.25},
    i/2/{\lmDRowC+\lmDH+0.25}}
  \node[anchor=south west, inner sep=0pt, font=\sffamily\lmDTxt\bfseries] at ({\c*\lmDP},\y) {(\l)};
\begin{scope}[shift={({\lmDP+0.5*\lmDW-\lmDLegHalf},{\lmDRowC-1.6})}]
  \fill[lmTeal!8] (0,-0.11) rectangle (0.5,0.11); \draw[lmDRv] (0,-0.11) rectangle (0.5,0.11);
  \node[right] at (0.55,0) {\ours{} relaxed-valid};
  \fill[lmTeal, opacity=0.25] (\lmDLegB,-0.11) rectangle ({\lmDLegB+0.5},0.11); \draw[lmDLoop] (\lmDLegB,-0.11) rectangle ({\lmDLegB+0.5},0.11);
  \node[right] at ({\lmDLegB+0.55},0) {\ours{} strict-valid};
  \fill[lmRefFill] (\lmDLegC,-0.11) rectangle ({\lmDLegC+0.5},0.11); \draw[lmDReal] (\lmDLegC,-0.11) rectangle ({\lmDLegC+0.5},0.11);
  \node[right] at ({\lmDLegC+0.55},0) {QMOF training set};
\end{scope}
\end{tikzpicture}

%% file: figures/fig_dist_data.tex
% Plotted values of figures/fig_dist.tex.
\def\lmDistAtomsCL{(0,0.0003828) (3.571,0.001208) (7.143,0.003343) (10.71,0.008157) (14.29,0.01765) (17.86,0.03416) (21.43,0.05975) (25,0.0957) (28.57,0.1425) (32.14,0.2001) (35.71,0.2686) (39.29,0.3476) (42.86,0.4353) (46.43,0.5275) (50,0.6185) (53.57,0.7027) (57.14,0.7764) (60.71,0.8392) (64.29,0.8932) (67.86,0.9409) (71.43,0.9838) (75,1.021) (78.57,1.049) (82.14,1.063) (85.71,1.061) (89.29,1.043) (92.86,1.011) (96.43,0.9684) (100,0.9189) (103.6,0.8645) (107.1,0.8074) (110.7,0.7492) (114.3,0.6919) (117.9,0.6368) (121.4,0.5846) (125,0.536) (128.6,0.4912) (132.1,0.4501) (135.7,0.4122) (139.3,0.3767) (142.9,0.3432) (146.4,0.3119) (150,0.2833) (153.6,0.2579) (157.1,0.2357) (160.7,0.2162) (164.3,0.1988) (167.9,0.1831) (171.4,0.1689) (175,0.1562) (178.6,0.145) (182.1,0.1355) (185.7,0.1277) (189.3,0.1214) (192.9,0.1162) (196.4,0.1117) (200,0.1077) (203.6,0.1039) (207.1,0.09999) (210.7,0.09583) (214.3,0.09137) (217.9,0.08675) (221.4,0.08223) (225,0.07802) (228.6,0.07416) (232.1,0.07053) (235.7,0.06695) (239.3,0.06328) (242.9,0.0595) (246.4,0.05568) (250,0.05199) (253.6,0.0486) (257.1,0.0457) (260.7,0.04338) (264.3,0.04158) (267.9,0.04007) (271.4,0.03861) (275,0.03707) (278.6,0.03548) (282.1,0.03395) (285.7,0.0326) (289.3,0.03147) (292.9,0.03056) (296.4,0.0298) (300,0.02904) (303.6,0.0281) (307.1,0.02691) (310.7,0.0255) (314.3,0.02405) (317.9,0.02277) (321.4,0.02177) (325,0.02097) (328.6,0.02022) (332.1,0.01938) (335.7,0.01843) (339.3,0.01743) (342.9,0.01646) (346.4,0.0155) (350,0.01456) (353.6,0.01368) (357.1,0.01296) (360.7,0.01247) (364.3,0.0122) (367.9,0.01208) (371.4,0.01201) (375,0.01188) (378.6,0.01165) (382.1,0.01128) (385.7,0.01078) (389.3,0.01021) (392.9,0.009646) (396.4,0.009116) (400,0.008606) (403.6,0.008067) (407.1,0.007476) (410.7,0.006872) (414.3,0.006335) (417.9,0.005921) (421.4,0.005618) (425,0.005366) (428.6,0.005101) (432.1,0.004789) (435.7,0.004438) (439.3,0.004074) (442.9,0.003731) (446.4,0.003424) (450,0.003162) (453.6,0.00294) (457.1,0.002748) (460.7,0.002561) (464.3,0.002356) (467.9,0.002134) (471.4,0.001915) (475,0.001715) (478.6,0.001535) (482.1,0.001361) (485.7,0.001187) (489.3,0.001018) (492.9,0.0008608) (496.4,0.0007112) (500,0.0005584)}
\def\lmDistAtomsCQ{(0,0.0004653) (3.571,0.001566) (7.143,0.004575) (10.71,0.01163) (14.29,0.0258) (17.86,0.05029) (21.43,0.08685) (25,0.1348) (28.57,0.1915) (32.14,0.2545) (35.71,0.3228) (39.29,0.3968) (42.86,0.4758) (46.43,0.5568) (50,0.6344) (53.57,0.7032) (57.14,0.76) (60.71,0.8047) (64.29,0.8394) (67.86,0.8672) (71.43,0.8901) (75,0.9089) (78.57,0.9232) (82.14,0.9314) (85.71,0.931) (89.29,0.9189) (92.86,0.8932) (96.43,0.8549) (100,0.808) (103.6,0.758) (107.1,0.7092) (110.7,0.6638) (114.3,0.6226) (117.9,0.5868) (121.4,0.5577) (125,0.5357) (128.6,0.5188) (132.1,0.5032) (135.7,0.4843) (139.3,0.4584) (142.9,0.4233) (146.4,0.379) (150,0.3291) (153.6,0.2799) (157.1,0.2381) (160.7,0.2074) (164.3,0.1885) (167.9,0.179) (171.4,0.1758) (175,0.175) (178.6,0.1734) (182.1,0.1692) (185.7,0.162) (189.3,0.1528) (192.9,0.143) (196.4,0.1336) (200,0.125) (203.6,0.1177) (207.1,0.1122) (210.7,0.1087) (214.3,0.1072) (217.9,0.1072) (221.4,0.1078) (225,0.1079) (228.6,0.1062) (232.1,0.1022) (235.7,0.09658) (239.3,0.09041) (242.9,0.0845) (246.4,0.07881) (250,0.07312) (253.6,0.0676) (257.1,0.06267) (260.7,0.05853) (264.3,0.05485) (267.9,0.05112) (271.4,0.04704) (275,0.04289) (278.6,0.03937) (282.1,0.03708) (285.7,0.036) (289.3,0.03554) (292.9,0.03499) (296.4,0.03397) (300,0.03252) (303.6,0.03095) (307.1,0.02964) (310.7,0.02886) (314.3,0.02858) (317.9,0.02839) (321.4,0.02766) (325,0.02596) (328.6,0.02352) (332.1,0.02112) (335.7,0.01964) (339.3,0.01941) (342.9,0.02009) (346.4,0.02097) (350,0.02133) (353.6,0.0208) (357.1,0.01939) (360.7,0.01748) (364.3,0.01555) (367.9,0.014) (371.4,0.01295) (375,0.01232) (378.6,0.01192) (382.1,0.01167) (385.7,0.01158) (389.3,0.01172) (392.9,0.01214) (396.4,0.01278) (400,0.01347) (403.6,0.01391) (407.1,0.01382) (410.7,0.01311) (414.3,0.01195) (417.9,0.01075) (421.4,0.009916) (425,0.009674) (428.6,0.009882) (432.1,0.01011) (435.7,0.009941) (439.3,0.009191) (442.9,0.007998) (446.4,0.006655) (450,0.005454) (453.6,0.004601) (457.1,0.004163) (460.7,0.004056) (464.3,0.004096) (467.9,0.004137) (471.4,0.004169) (475,0.00429) (478.6,0.00455) (482.1,0.00485) (485.7,0.004979) (489.3,0.004776) (492.9,0.004239) (496.4,0.003496) (500,0.002688)}
\def\lmDistAtomsCV{(0,0.0005963) (3.571,0.001818) (7.143,0.004895) (10.71,0.01168) (14.29,0.02479) (17.86,0.04711) (21.43,0.08083) (25,0.1267) (28.57,0.1838) (32.14,0.2511) (35.71,0.3275) (39.29,0.4123) (42.86,0.5037) (46.43,0.5975) (50,0.688) (53.57,0.7692) (57.14,0.8376) (60.71,0.8929) (64.29,0.9374) (67.86,0.9741) (71.43,1.005) (75,1.029) (78.57,1.045) (82.14,1.049) (85.71,1.038) (89.29,1.014) (92.86,0.9768) (96.43,0.9312) (100,0.8796) (103.6,0.8243) (107.1,0.7671) (110.7,0.7098) (114.3,0.654) (117.9,0.6009) (121.4,0.5511) (125,0.5051) (128.6,0.4627) (132.1,0.4236) (135.7,0.3874) (139.3,0.3533) (142.9,0.3213) (146.4,0.2915) (150,0.2646) (153.6,0.2408) (157.1,0.2202) (160.7,0.2022) (164.3,0.1863) (167.9,0.1718) (171.4,0.1587) (175,0.1469) (178.6,0.1365) (182.1,0.1276) (185.7,0.1201) (189.3,0.1139) (192.9,0.1086) (196.4,0.1041) (200,0.1) (203.6,0.09619) (207.1,0.09249) (210.7,0.08876) (214.3,0.08497) (217.9,0.08115) (221.4,0.07742) (225,0.07383) (228.6,0.07041) (232.1,0.06712) (235.7,0.06386) (239.3,0.06051) (242.9,0.05703) (246.4,0.0535) (250,0.05012) (253.6,0.04711) (257.1,0.04459) (260.7,0.04256) (264.3,0.04089) (267.9,0.03937) (271.4,0.03784) (275,0.03622) (278.6,0.03459) (282.1,0.03304) (285.7,0.03166) (289.3,0.0305) (292.9,0.02957) (296.4,0.02883) (300,0.02818) (303.6,0.02747) (307.1,0.02659) (310.7,0.02552) (314.3,0.02438) (317.9,0.0233) (321.4,0.0224) (325,0.02162) (328.6,0.0208) (332.1,0.01984) (335.7,0.01874) (339.3,0.01761) (342.9,0.01656) (346.4,0.01561) (350,0.01478) (353.6,0.01407) (357.1,0.01354) (360.7,0.01321) (364.3,0.01303) (367.9,0.01293) (371.4,0.0128) (375,0.01259) (378.6,0.01226) (382.1,0.01184) (385.7,0.01133) (389.3,0.01079) (392.9,0.01024) (396.4,0.009737) (400,0.009277) (403.6,0.008821) (407.1,0.008333) (410.7,0.007824) (414.3,0.007354) (417.9,0.006977) (421.4,0.006689) (425,0.006423) (428.6,0.006108) (432.1,0.005712) (435.7,0.005252) (439.3,0.004771) (442.9,0.004317) (446.4,0.00393) (450,0.003635) (453.6,0.003432) (457.1,0.00329) (460.7,0.003159) (464.3,0.003) (467.9,0.002805) (471.4,0.002587) (475,0.002364) (478.6,0.002143) (482.1,0.001927) (485.7,0.001715) (489.3,0.001505) (492.9,0.001292) (496.4,0.001067) (500,0.0008269)}
\def\lmDistDensityCL{(0,6.955e-07) (0.02143,8.638e-06) (0.04286,8.285e-05) (0.06429,0.0006178) (0.08571,0.003613) (0.1071,0.01673) (0.1286,0.06204) (0.15,0.1866) (0.1714,0.4618) (0.1929,0.9586) (0.2143,1.712) (0.2357,2.719) (0.2571,3.978) (0.2786,5.514) (0.3,7.331) (0.3214,9.365) (0.3429,11.49) (0.3643,13.57) (0.3857,15.47) (0.4071,17.09) (0.4286,18.34) (0.45,19.19) (0.4714,19.7) (0.4929,20.05) (0.5143,20.42) (0.5357,20.86) (0.5571,21.3) (0.5786,21.62) (0.6,21.76) (0.6214,21.74) (0.6429,21.62) (0.6643,21.48) (0.6857,21.36) (0.7071,21.23) (0.7286,21.06) (0.75,20.85) (0.7714,20.63) (0.7929,20.41) (0.8143,20.14) (0.8357,19.82) (0.8571,19.51) (0.8786,19.25) (0.9,18.98) (0.9214,18.63) (0.9429,18.24) (0.9643,17.92) (0.9857,17.76) (1.007,17.81) (1.029,18.05) (1.05,18.45) (1.071,19.01) (1.093,19.69) (1.114,20.48) (1.136,21.43) (1.157,22.6) (1.179,24.02) (1.2,25.63) (1.221,27.37) (1.243,29.16) (1.264,31.06) (1.286,33.17) (1.307,35.62) (1.329,38.5) (1.35,41.85) (1.371,45.66) (1.393,49.98) (1.414,54.93) (1.436,60.61) (1.457,67.04) (1.479,74.1) (1.5,81.48) (1.521,88.68) (1.543,95.18) (1.564,100.7) (1.586,105) (1.607,108.2) (1.629,110.1) (1.65,110.6) (1.671,109.8) (1.693,107.8) (1.714,105.1) (1.736,101.9) (1.757,98.47) (1.779,94.76) (1.8,90.78) (1.821,86.62) (1.843,82.4) (1.864,78.2) (1.886,74.07) (1.907,70.13) (1.929,66.55) (1.95,63.41) (1.971,60.58) (1.993,57.92) (2.014,55.35) (2.036,52.85) (2.057,50.41) (2.079,48.03) (2.1,45.79) (2.121,43.73) (2.143,41.79) (2.164,39.87) (2.186,37.94) (2.207,36.12) (2.229,34.54) (2.25,33.19) (2.271,31.97) (2.293,30.73) (2.314,29.42) (2.336,28.09) (2.357,26.83) (2.379,25.68) (2.4,24.6) (2.421,23.57) (2.443,22.54) (2.464,21.52) (2.486,20.48) (2.507,19.42) (2.529,18.34) (2.55,17.24) (2.571,16.13) (2.593,15.02) (2.614,13.98) (2.636,13.06) (2.657,12.25) (2.679,11.5) (2.7,10.78) (2.721,10.1) (2.743,9.438) (2.764,8.788) (2.786,8.167) (2.807,7.568) (2.829,6.966) (2.85,6.366) (2.871,5.807) (2.893,5.319) (2.914,4.894) (2.936,4.508) (2.957,4.143) (2.979,3.795) (3,3.476)}
\def\lmDistDensityCQ{(0,0.03356) (0.02143,0.1155) (0.04286,0.3086) (0.06429,0.6478) (0.08571,1.089) (0.1071,1.506) (0.1286,1.78) (0.15,1.9) (0.1714,1.986) (0.1929,2.238) (0.2143,2.817) (0.2357,3.733) (0.2571,4.877) (0.2786,6.191) (0.3,7.735) (0.3214,9.54) (0.3429,11.46) (0.3643,13.27) (0.3857,14.79) (0.4071,15.97) (0.4286,16.75) (0.45,17.07) (0.4714,17.08) (0.4929,17.18) (0.5143,17.81) (0.5357,19.01) (0.5571,20.47) (0.5786,21.8) (0.6,22.82) (0.6214,23.57) (0.6429,24.14) (0.6643,24.58) (0.6857,25.02) (0.7071,25.54) (0.7286,26.05) (0.75,26.29) (0.7714,26.01) (0.7929,25.14) (0.8143,23.76) (0.8357,22.16) (0.8571,20.73) (0.8786,19.81) (0.9,19.65) (0.9214,20.27) (0.9429,21.45) (0.9643,22.67) (0.9857,23.42) (1.007,23.49) (1.029,23.18) (1.05,22.97) (1.071,23.22) (1.093,23.92) (1.114,25.04) (1.136,26.56) (1.157,28.38) (1.179,30.19) (1.2,31.7) (1.221,32.87) (1.243,34.03) (1.264,35.6) (1.286,37.8) (1.307,40.38) (1.329,42.8) (1.35,44.78) (1.371,46.6) (1.393,48.83) (1.414,51.86) (1.436,55.79) (1.457,60.44) (1.479,65.34) (1.5,69.74) (1.521,73.14) (1.543,75.73) (1.564,78.16) (1.586,80.8) (1.607,83.34) (1.629,85.11) (1.65,85.75) (1.671,85.56) (1.693,85.11) (1.714,84.62) (1.736,83.85) (1.757,82.42) (1.779,80.32) (1.8,77.94) (1.821,75.63) (1.843,73.33) (1.864,70.71) (1.886,67.63) (1.907,64.46) (1.929,61.65) (1.95,59.39) (1.971,57.57) (1.993,55.95) (2.014,54.34) (2.036,52.62) (2.057,50.76) (2.079,48.81) (2.1,46.87) (2.121,45.09) (2.143,43.5) (2.164,42) (2.186,40.37) (2.207,38.56) (2.229,36.77) (2.25,35.23) (2.271,34.04) (2.293,33.14) (2.314,32.46) (2.336,31.78) (2.357,30.83) (2.379,29.48) (2.4,27.99) (2.421,26.83) (2.443,26.28) (2.464,26.13) (2.486,25.84) (2.507,25.03) (2.529,23.7) (2.55,22.2) (2.571,20.78) (2.593,19.5) (2.614,18.28) (2.636,17.16) (2.657,16.25) (2.679,15.51) (2.7,14.79) (2.721,14.06) (2.743,13.39) (2.764,12.79) (2.786,12.12) (2.807,11.42) (2.829,10.8) (2.85,10.26) (2.871,9.706) (2.893,9.116) (2.914,8.586) (2.936,8.153) (2.957,7.768) (2.979,7.389) (3,7.027)}
\def\lmDistDensityCV{(0,5.637e-07) (0.02143,6.894e-06) (0.04286,6.52e-05) (0.06429,0.0004806) (0.08571,0.002785) (0.1071,0.01283) (0.1286,0.04751) (0.15,0.1431) (0.1714,0.3555) (0.1929,0.7419) (0.2143,1.333) (0.2357,2.131) (0.2571,3.139) (0.2786,4.378) (0.3,5.848) (0.3214,7.495) (0.3429,9.231) (0.3643,10.96) (0.3857,12.6) (0.4071,14.05) (0.4286,15.2) (0.45,16.02) (0.4714,16.56) (0.4929,16.97) (0.5143,17.39) (0.5357,17.86) (0.5571,18.31) (0.5786,18.65) (0.6,18.85) (0.6214,18.93) (0.6429,18.94) (0.6643,18.96) (0.6857,19.01) (0.7071,19.04) (0.7286,19.01) (0.75,18.88) (0.7714,18.7) (0.7929,18.5) (0.8143,18.29) (0.8357,18.09) (0.8571,17.92) (0.8786,17.79) (0.9,17.65) (0.9214,17.45) (0.9429,17.23) (0.9643,17.08) (0.9857,17.05) (1.007,17.14) (1.029,17.35) (1.05,17.65) (1.071,18.06) (1.093,18.6) (1.114,19.31) (1.136,20.18) (1.157,21.2) (1.179,22.37) (1.2,23.67) (1.221,25.09) (1.243,26.6) (1.264,28.22) (1.286,30.01) (1.307,32.01) (1.329,34.29) (1.35,36.94) (1.371,40.05) (1.393,43.74) (1.414,48.1) (1.436,53.15) (1.457,58.85) (1.479,65.1) (1.5,71.64) (1.521,78.04) (1.543,83.85) (1.564,88.79) (1.586,92.81) (1.607,95.93) (1.629,98.11) (1.65,99.34) (1.671,99.64) (1.693,99.13) (1.714,97.92) (1.736,96.15) (1.757,93.9) (1.779,91.18) (1.8,88.07) (1.821,84.7) (1.843,81.25) (1.864,77.83) (1.886,74.53) (1.907,71.46) (1.929,68.71) (1.95,66.3) (1.971,64.07) (1.993,61.88) (2.014,59.67) (2.036,57.47) (2.057,55.29) (2.079,53.17) (2.1,51.14) (2.121,49.25) (2.143,47.5) (2.164,45.83) (2.186,44.22) (2.207,42.66) (2.229,41.21) (2.25,39.89) (2.271,38.63) (2.293,37.35) (2.314,36) (2.336,34.65) (2.357,33.38) (2.379,32.21) (2.4,31.09) (2.421,29.96) (2.443,28.79) (2.464,27.59) (2.486,26.39) (2.507,25.21) (2.529,24.03) (2.55,22.83) (2.571,21.6) (2.593,20.37) (2.614,19.2) (2.636,18.13) (2.657,17.13) (2.679,16.17) (2.7,15.23) (2.721,14.32) (2.743,13.45) (2.764,12.62) (2.786,11.86) (2.807,11.14) (2.829,10.43) (2.85,9.689) (2.871,8.947) (2.893,8.259) (2.914,7.666) (2.936,7.177) (2.957,6.777) (2.979,6.431) (3,6.097)}
\def\lmDistLcdCL{(0,1.35e-07) (0.08571,9.365e-07) (0.1714,5.475e-06) (0.2571,2.711e-05) (0.3429,0.0001145) (0.4286,0.0004174) (0.5143,0.001336) (0.6,0.003846) (0.6857,0.01024) (0.7714,0.02588) (0.8571,0.06291) (0.9429,0.147) (1.029,0.3274) (1.114,0.6887) (1.2,1.362) (1.286,2.529) (1.371,4.413) (1.457,7.242) (1.543,11.19) (1.629,16.31) (1.714,22.45) (1.8,29.22) (1.886,36.08) (1.971,42.42) (2.057,47.69) (2.143,51.49) (2.229,53.61) (2.314,54.04) (2.4,52.92) (2.486,50.52) (2.571,47.2) (2.657,43.34) (2.743,39.22) (2.829,35.08) (2.914,31.09) (3,27.38) (3.086,24.07) (3.171,21.21) (3.257,18.8) (3.343,16.78) (3.429,15.09) (3.514,13.66) (3.6,12.43) (3.686,11.37) (3.771,10.44) (3.857,9.624) (3.943,8.892) (4.029,8.238) (4.114,7.661) (4.2,7.161) (4.286,6.734) (4.371,6.37) (4.457,6.055) (4.543,5.772) (4.629,5.506) (4.714,5.246) (4.8,4.99) (4.886,4.745) (4.971,4.517) (5.057,4.306) (5.143,4.107) (5.229,3.915) (5.314,3.729) (5.4,3.55) (5.486,3.379) (5.571,3.215) (5.657,3.057) (5.743,2.909) (5.829,2.779) (5.914,2.674) (6,2.596) (6.086,2.538) (6.171,2.49) (6.257,2.443) (6.343,2.396) (6.429,2.35) (6.514,2.308) (6.6,2.272) (6.686,2.243) (6.771,2.221) (6.857,2.208) (6.943,2.202) (7.029,2.201) (7.114,2.203) (7.2,2.207) (7.286,2.212) (7.371,2.218) (7.457,2.223) (7.543,2.227) (7.629,2.228) (7.714,2.224) (7.8,2.206) (7.886,2.169) (7.971,2.113) (8.057,2.043) (8.143,1.971) (8.229,1.909) (8.314,1.862) (8.4,1.83) (8.486,1.809) (8.571,1.792) (8.657,1.774) (8.743,1.75) (8.829,1.718) (8.914,1.681) (9,1.646) (9.086,1.617) (9.171,1.597) (9.257,1.586) (9.343,1.58) (9.429,1.574) (9.514,1.563) (9.6,1.545) (9.686,1.52) (9.771,1.489) (9.857,1.454) (9.943,1.418) (10.03,1.386) (10.11,1.362) (10.2,1.347) (10.29,1.338) (10.37,1.33) (10.46,1.323) (10.54,1.318) (10.63,1.314) (10.71,1.313) (10.8,1.315) (10.89,1.315) (10.97,1.311) (11.06,1.302) (11.14,1.291) (11.23,1.281) (11.31,1.277) (11.4,1.278) (11.49,1.282) (11.57,1.284) (11.66,1.284) (11.74,1.28) (11.83,1.275) (11.91,1.272) (12,1.273)}
\def\lmDistLcdCQ{(0,6.715e-06) (0.08571,3.583e-05) (0.1714,0.0001613) (0.2571,0.0006163) (0.3429,0.002019) (0.4286,0.005766) (0.5143,0.01471) (0.6,0.03474) (0.6857,0.07874) (0.7714,0.1754) (0.8571,0.3847) (0.9429,0.8162) (1.029,1.644) (1.114,3.1) (1.2,5.443) (1.286,8.894) (1.371,13.57) (1.457,19.4) (1.543,26.1) (1.629,33.1) (1.714,39.63) (1.8,44.83) (1.886,48.04) (1.971,48.95) (2.057,47.71) (2.143,44.85) (2.229,41.05) (2.314,36.92) (2.4,32.86) (2.486,29.09) (2.571,25.7) (2.657,22.71) (2.743,20.15) (2.829,18) (2.914,16.23) (3,14.8) (3.086,13.64) (3.171,12.7) (3.257,11.94) (3.343,11.35) (3.429,10.91) (3.514,10.6) (3.6,10.4) (3.686,10.25) (3.771,10.14) (3.857,10.03) (3.943,9.928) (4.029,9.83) (4.114,9.729) (4.2,9.6) (4.286,9.422) (4.371,9.189) (4.457,8.919) (4.543,8.629) (4.629,8.318) (4.714,7.97) (4.8,7.576) (4.886,7.146) (4.971,6.712) (5.057,6.31) (5.143,5.964) (5.229,5.683) (5.314,5.454) (5.4,5.253) (5.486,5.054) (5.571,4.849) (5.657,4.652) (5.743,4.48) (5.829,4.338) (5.914,4.213) (6,4.088) (6.086,3.952) (6.171,3.805) (6.257,3.657) (6.343,3.518) (6.429,3.402) (6.514,3.319) (6.6,3.283) (6.686,3.302) (6.771,3.37) (6.857,3.463) (6.943,3.548) (7.029,3.603) (7.114,3.625) (7.2,3.626) (7.286,3.615) (7.371,3.593) (7.457,3.553) (7.543,3.497) (7.629,3.434) (7.714,3.375) (7.8,3.315) (7.886,3.232) (7.971,3.107) (8.057,2.937) (8.143,2.744) (8.229,2.562) (8.314,2.41) (8.4,2.289) (8.486,2.182) (8.571,2.078) (8.657,1.978) (8.743,1.89) (8.829,1.815) (8.914,1.747) (9,1.686) (9.086,1.636) (9.171,1.605) (9.257,1.592) (9.343,1.592) (9.429,1.599) (9.514,1.612) (9.6,1.631) (9.686,1.658) (9.771,1.693) (9.857,1.734) (9.943,1.772) (10.03,1.792) (10.11,1.775) (10.2,1.715) (10.29,1.625) (10.37,1.534) (10.46,1.468) (10.54,1.438) (10.63,1.434) (10.71,1.439) (10.8,1.44) (10.89,1.432) (10.97,1.419) (11.06,1.406) (11.14,1.395) (11.23,1.385) (11.31,1.37) (11.4,1.348) (11.49,1.322) (11.57,1.295) (11.66,1.269) (11.74,1.245) (11.83,1.22) (11.91,1.191) (12,1.157)}
\def\lmDistLcdCV{(0,6.079e-05) (0.08571,0.0002049) (0.1714,0.0005928) (0.2571,0.001489) (0.3429,0.003307) (0.4286,0.006677) (0.5143,0.01274) (0.6,0.02397) (0.6857,0.04597) (0.7714,0.09065) (0.8571,0.1813) (0.9429,0.3606) (1.029,0.7001) (1.114,1.311) (1.2,2.35) (1.286,4.016) (1.371,6.529) (1.457,10.09) (1.543,14.79) (1.629,20.59) (1.714,27.22) (1.8,34.19) (1.886,40.91) (1.971,46.77) (2.057,51.27) (2.143,54.13) (2.229,55.26) (2.314,54.72) (2.4,52.74) (2.486,49.65) (2.571,45.83) (2.657,41.63) (2.743,37.34) (2.829,33.17) (2.914,29.24) (3,25.67) (3.086,22.51) (3.171,19.8) (3.257,17.51) (3.343,15.61) (3.429,14.01) (3.514,12.67) (3.6,11.53) (3.686,10.54) (3.771,9.677) (3.857,8.917) (3.943,8.245) (4.029,7.656) (4.114,7.144) (4.2,6.707) (4.286,6.337) (4.371,6.022) (4.457,5.745) (4.543,5.485) (4.629,5.231) (4.714,4.977) (4.8,4.727) (4.886,4.489) (4.971,4.27) (5.057,4.072) (5.143,3.894) (5.229,3.731) (5.314,3.578) (5.4,3.431) (5.486,3.288) (5.571,3.149) (5.657,3.013) (5.743,2.885) (5.829,2.769) (5.914,2.67) (6,2.589) (6.086,2.524) (6.171,2.467) (6.257,2.414) (6.343,2.363) (6.429,2.317) (6.514,2.277) (6.6,2.243) (6.686,2.212) (6.771,2.185) (6.857,2.163) (6.943,2.147) (7.029,2.136) (7.114,2.129) (7.2,2.124) (7.286,2.123) (7.371,2.124) (7.457,2.129) (7.543,2.135) (7.629,2.14) (7.714,2.134) (7.8,2.111) (7.886,2.068) (7.971,2.007) (8.057,1.936) (8.143,1.866) (8.229,1.803) (8.314,1.751) (8.4,1.711) (8.486,1.68) (8.571,1.657) (8.657,1.636) (8.743,1.612) (8.829,1.583) (8.914,1.551) (9,1.52) (9.086,1.495) (9.171,1.477) (9.257,1.465) (9.343,1.453) (9.429,1.438) (9.514,1.42) (9.6,1.4) (9.686,1.378) (9.771,1.356) (9.857,1.331) (9.943,1.306) (10.03,1.283) (10.11,1.265) (10.2,1.251) (10.29,1.241) (10.37,1.23) (10.46,1.219) (10.54,1.21) (10.63,1.203) (10.71,1.201) (10.8,1.201) (10.89,1.2) (10.97,1.196) (11.06,1.187) (11.14,1.175) (11.23,1.162) (11.31,1.152) (11.4,1.145) (11.49,1.139) (11.57,1.135) (11.66,1.131) (11.74,1.129) (11.83,1.127) (11.91,1.127) (12,1.129)}
\def\lmDistPldCL{(0,0.0256) (0.08571,0.08067) (0.1714,0.2393) (0.2571,0.6556) (0.3429,1.64) (0.4286,3.725) (0.5143,7.656) (0.6,14.22) (0.6857,23.88) (0.7714,36.29) (0.8571,50.08) (0.9429,63) (1.029,72.69) (1.114,77.53) (1.2,77.11) (1.286,72.29) (1.371,64.61) (1.457,55.73) (1.543,46.92) (1.629,38.98) (1.714,32.24) (1.8,26.74) (1.886,22.35) (1.971,18.9) (2.057,16.19) (2.143,14.06) (2.229,12.36) (2.314,11) (2.4,9.882) (2.486,8.96) (2.571,8.199) (2.657,7.571) (2.743,7.051) (2.829,6.608) (2.914,6.212) (3,5.84) (3.086,5.485) (3.171,5.15) (3.257,4.843) (3.343,4.573) (3.429,4.341) (3.514,4.141) (3.6,3.96) (3.686,3.786) (3.771,3.613) (3.857,3.443) (3.943,3.282) (4.029,3.136) (4.114,3.01) (4.2,2.901) (4.286,2.807) (4.371,2.724) (4.457,2.653) (4.543,2.598) (4.629,2.56) (4.714,2.532) (4.8,2.503) (4.886,2.462) (4.971,2.409) (5.057,2.351) (5.143,2.301) (5.229,2.267) (5.314,2.252) (5.4,2.252) (5.486,2.259) (5.571,2.266) (5.657,2.267) (5.743,2.262) (5.829,2.255) (5.914,2.253) (6,2.26) (6.086,2.276) (6.171,2.3) (6.257,2.328) (6.343,2.352) (6.429,2.364) (6.514,2.358) (6.6,2.331) (6.686,2.293) (6.771,2.255) (6.857,2.225) (6.943,2.208) (7.029,2.203) (7.114,2.204) (7.2,2.205) (7.286,2.201) (7.371,2.194) (7.457,2.186) (7.543,2.176) (7.629,2.159) (7.714,2.128) (7.8,2.086) (7.886,2.04) (7.971,2.001) (8.057,1.974) (8.143,1.951) (8.229,1.927) (8.314,1.898) (8.4,1.868) (8.486,1.84) (8.571,1.816) (8.657,1.794) (8.743,1.776) (8.829,1.762) (8.914,1.752) (9,1.744) (9.086,1.732) (9.171,1.716) (9.257,1.695) (9.343,1.67) (9.429,1.641) (9.514,1.612) (9.6,1.584) (9.686,1.56) (9.771,1.539) (9.857,1.515) (9.943,1.485) (10.03,1.449) (10.11,1.411) (10.2,1.376) (10.29,1.346) (10.37,1.317) (10.46,1.287) (10.54,1.258) (10.63,1.232) (10.71,1.212) (10.8,1.193) (10.89,1.172) (10.97,1.146) (11.06,1.116) (11.14,1.085) (11.23,1.054) (11.31,1.025) (11.4,0.9949) (11.49,0.9653) (11.57,0.9379) (11.66,0.9148) (11.74,0.8957) (11.83,0.8777) (11.91,0.8565) (12,0.8287)}
\def\lmDistPldCQ{(0,0.1774) (0.08571,0.3573) (0.1714,0.7723) (0.2571,1.707) (0.3429,3.667) (0.4286,7.411) (0.5143,13.83) (0.6,23.56) (0.6857,36.42) (0.7714,50.96) (0.8571,64.47) (0.9429,73.92) (1.029,77.17) (1.114,73.86) (1.2,65.43) (1.286,54.31) (1.371,42.88) (1.457,32.8) (1.543,24.84) (1.629,19.07) (1.714,15.17) (1.8,12.7) (1.886,11.25) (1.971,10.5) (2.057,10.22) (2.143,10.2) (2.229,10.25) (2.314,10.26) (2.4,10.14) (2.486,9.93) (2.571,9.67) (2.657,9.42) (2.743,9.199) (2.829,8.996) (2.914,8.789) (3,8.566) (3.086,8.336) (3.171,8.113) (3.257,7.905) (3.343,7.7) (3.429,7.486) (3.514,7.261) (3.6,7.034) (3.686,6.797) (3.771,6.515) (3.857,6.163) (3.943,5.756) (4.029,5.353) (4.114,5.014) (4.2,4.768) (4.286,4.607) (4.371,4.514) (4.457,4.474) (4.543,4.475) (4.629,4.505) (4.714,4.547) (4.8,4.584) (4.886,4.588) (4.971,4.528) (5.057,4.385) (5.143,4.169) (5.229,3.92) (5.314,3.693) (5.4,3.52) (5.486,3.393) (5.571,3.283) (5.657,3.169) (5.743,3.057) (5.829,2.97) (5.914,2.922) (6,2.908) (6.086,2.908) (6.171,2.898) (6.257,2.867) (6.343,2.807) (6.429,2.717) (6.514,2.605) (6.6,2.483) (6.686,2.373) (6.771,2.294) (6.857,2.259) (6.943,2.27) (7.029,2.312) (7.114,2.362) (7.2,2.398) (7.286,2.418) (7.371,2.44) (7.457,2.49) (7.543,2.574) (7.629,2.664) (7.714,2.707) (7.8,2.663) (7.886,2.523) (7.971,2.326) (8.057,2.129) (8.143,1.982) (8.229,1.904) (8.314,1.881) (8.4,1.888) (8.486,1.9) (8.571,1.905) (8.657,1.901) (8.743,1.896) (8.829,1.899) (8.914,1.919) (9,1.956) (9.086,1.998) (9.171,2.027) (9.257,2.025) (9.343,1.985) (9.429,1.91) (9.514,1.818) (9.6,1.734) (9.686,1.673) (9.771,1.628) (9.857,1.575) (9.943,1.492) (10.03,1.38) (10.11,1.264) (10.2,1.178) (10.29,1.14) (10.37,1.148) (10.46,1.18) (10.54,1.205) (10.63,1.198) (10.71,1.147) (10.8,1.063) (10.89,0.9688) (10.97,0.8931) (11.06,0.8478) (11.14,0.8264) (11.23,0.8127) (11.31,0.7934) (11.4,0.7661) (11.49,0.7381) (11.57,0.7204) (11.66,0.7197) (11.74,0.7323) (11.83,0.7451) (11.91,0.7433) (12,0.72)}
\def\lmDistPldCV{(0,0.1151) (0.08571,0.255) (0.1714,0.5751) (0.2571,1.285) (0.3429,2.767) (0.4286,5.615) (0.5143,10.58) (0.6,18.34) (0.6857,29.1) (0.7714,42.19) (0.8571,55.93) (0.9429,68.02) (1.029,76.27) (1.114,79.41) (1.2,77.44) (1.286,71.43) (1.371,63.03) (1.457,53.81) (1.543,44.94) (1.629,37.11) (1.714,30.56) (1.8,25.28) (1.886,21.1) (1.971,17.83) (2.057,15.26) (2.143,13.24) (2.229,11.62) (2.314,10.31) (2.4,9.248) (2.486,8.385) (2.571,7.68) (2.657,7.103) (2.743,6.621) (2.829,6.206) (2.914,5.832) (3,5.486) (3.086,5.165) (3.171,4.873) (3.257,4.616) (3.343,4.391) (3.429,4.192) (3.514,4.009) (3.6,3.835) (3.686,3.663) (3.771,3.488) (3.857,3.315) (3.943,3.15) (4.029,3.003) (4.114,2.879) (4.2,2.779) (4.286,2.7) (4.371,2.635) (4.457,2.58) (4.543,2.532) (4.629,2.489) (4.714,2.45) (4.8,2.411) (4.886,2.37) (4.971,2.327) (5.057,2.285) (5.143,2.25) (5.229,2.227) (5.314,2.214) (5.4,2.211) (5.486,2.212) (5.571,2.213) (5.657,2.21) (5.743,2.203) (5.829,2.194) (5.914,2.185) (6,2.178) (6.086,2.176) (6.171,2.179) (6.257,2.186) (6.343,2.191) (6.429,2.187) (6.514,2.172) (6.6,2.145) (6.686,2.11) (6.771,2.076) (6.857,2.047) (6.943,2.027) (7.029,2.017) (7.114,2.016) (7.2,2.018) (7.286,2.019) (7.371,2.016) (7.457,2.012) (7.543,2.005) (7.629,1.987) (7.714,1.955) (7.8,1.908) (7.886,1.857) (7.971,1.81) (8.057,1.774) (8.143,1.745) (8.229,1.717) (8.314,1.688) (8.4,1.66) (8.486,1.636) (8.571,1.616) (8.657,1.599) (8.743,1.585) (8.829,1.571) (8.914,1.558) (9,1.542) (9.086,1.524) (9.171,1.505) (9.257,1.486) (9.343,1.467) (9.429,1.448) (9.514,1.426) (9.6,1.401) (9.686,1.375) (9.771,1.35) (9.857,1.325) (9.943,1.299) (10.03,1.272) (10.11,1.245) (10.2,1.218) (10.29,1.191) (10.37,1.161) (10.46,1.13) (10.54,1.1) (10.63,1.075) (10.71,1.056) (10.8,1.037) (10.89,1.015) (10.97,0.9875) (11.06,0.9561) (11.14,0.9244) (11.23,0.8946) (11.31,0.8667) (11.4,0.8401) (11.49,0.8154) (11.57,0.7941) (11.66,0.7774) (11.74,0.7649) (11.83,0.7542) (11.91,0.7414) (12,0.7231)}
\def\lmDistVoidCL{(0,0.009235) (0.007143,0.01809) (0.01429,0.03258) (0.02143,0.05611) (0.02857,0.09214) (0.03571,0.1404) (0.04286,0.1956) (0.05,0.2537) (0.05714,0.3191) (0.06429,0.4054) (0.07143,0.5318) (0.07857,0.7199) (0.08571,0.9927) (0.09286,1.372) (0.1,1.877) (0.1071,2.539) (0.1143,3.422) (0.1214,4.637) (0.1286,6.339) (0.1357,8.721) (0.1429,12.01) (0.15,16.51) (0.1571,22.59) (0.1643,30.76) (0.1714,41.59) (0.1786,55.79) (0.1857,74.15) (0.1929,97.58) (0.2,126.9) (0.2071,162.8) (0.2143,205.3) (0.2214,254.1) (0.2286,307.8) (0.2357,364.4) (0.2429,421.5) (0.25,476.2) (0.2571,525.6) (0.2643,566.3) (0.2714,595.2) (0.2786,609.6) (0.2857,607.9) (0.2929,590.3) (0.3,558.6) (0.3071,516.1) (0.3143,467) (0.3214,415.7) (0.3286,366) (0.3357,320.4) (0.3429,280.1) (0.35,245.4) (0.3571,216.3) (0.3643,192.2) (0.3714,172.4) (0.3786,156) (0.3857,142.3) (0.3929,130.8) (0.4,121.1) (0.4071,112.7) (0.4143,105.2) (0.4214,98.27) (0.4286,91.81) (0.4357,85.84) (0.4429,80.51) (0.45,75.84) (0.4571,71.74) (0.4643,68.01) (0.4714,64.51) (0.4786,61.21) (0.4857,58.1) (0.4929,55.2) (0.5,52.57) (0.5071,50.22) (0.5143,48.12) (0.5214,46.25) (0.5286,44.61) (0.5357,43.28) (0.5429,42.26) (0.55,41.47) (0.5571,40.74) (0.5643,39.99) (0.5714,39.32) (0.5786,38.96) (0.5857,39.1) (0.5929,39.72) (0.6,40.67) (0.6071,41.77) (0.6143,42.93) (0.6214,44.14) (0.6286,45.38) (0.6357,46.57) (0.6429,47.58) (0.65,48.37) (0.6571,48.98) (0.6643,49.5) (0.6714,49.98) (0.6786,50.37) (0.6857,50.47) (0.6929,50.11) (0.7,49.26) (0.7071,48.12) (0.7143,47.07) (0.7214,46.47) (0.7286,46.47) (0.7357,46.93) (0.7429,47.58) (0.75,48.19) (0.7571,48.68) (0.7643,49.16) (0.7714,49.89) (0.7786,51.22) (0.7857,53.24) (0.7929,55.59) (0.8,57.49) (0.8071,58.16) (0.8143,57.16) (0.8214,54.46) (0.8286,50.35) (0.8357,45.25) (0.8429,39.65) (0.85,33.96) (0.8571,28.5) (0.8643,23.41) (0.8714,18.82) (0.8786,14.87) (0.8857,11.68) (0.8929,9.171) (0.9,7.063) (0.9071,5.117) (0.9143,3.329) (0.9214,1.875) (0.9286,0.8929) (0.9357,0.3546) (0.9429,0.1165) (0.95,0.03152) (0.9571,0.007006) (0.9643,0.001277) (0.9714,0.0001909) (0.9786,2.337e-05) (0.9857,2.342e-06) (0.9929,1.921e-07) (1,1.288e-08)}
\def\lmDistVoidCQ{(0,0.7328) (0.007143,1.127) (0.01429,1.522) (0.02143,1.891) (0.02857,2.272) (0.03571,2.727) (0.04286,3.288) (0.05,3.988) (0.05714,4.909) (0.06429,6.141) (0.07143,7.682) (0.07857,9.428) (0.08571,11.29) (0.09286,13.31) (0.1,15.6) (0.1071,18.25) (0.1143,21.36) (0.1214,25.1) (0.1286,29.74) (0.1357,35.54) (0.1429,42.65) (0.15,51.2) (0.1571,61.48) (0.1643,73.96) (0.1714,89.2) (0.1786,107.6) (0.1857,129.5) (0.1929,154.9) (0.2,183.6) (0.2071,215.8) (0.2143,251.8) (0.2214,292.1) (0.2286,336.7) (0.2357,384.2) (0.2429,430.9) (0.25,472) (0.2571,502.4) (0.2643,519.5) (0.2714,522.7) (0.2786,512.8) (0.2857,491.5) (0.2929,460.4) (0.3,421.7) (0.3071,378.2) (0.3143,333.1) (0.3214,290) (0.3286,251.7) (0.3357,220.3) (0.3429,196.3) (0.35,179) (0.3571,166.8) (0.3643,158) (0.3714,151.3) (0.3786,145.6) (0.3857,140.4) (0.3929,135.2) (0.4,129.9) (0.4071,124.8) (0.4143,120.1) (0.4214,115.7) (0.4286,111.2) (0.4357,106.2) (0.4429,100.5) (0.45,93.97) (0.4571,87.17) (0.4643,80.95) (0.4714,76.07) (0.4786,72.82) (0.4857,70.95) (0.4929,69.84) (0.5,68.85) (0.5071,67.62) (0.5143,66.18) (0.5214,64.57) (0.5286,62.59) (0.5357,60.04) (0.5429,57.08) (0.55,54.18) (0.5571,51.9) (0.5643,50.61) (0.5714,50.28) (0.5786,50.58) (0.5857,51.14) (0.5929,51.79) (0.6,52.72) (0.6071,54.16) (0.6143,56.03) (0.6214,57.89) (0.6286,59.31) (0.6357,60.11) (0.6429,60.42) (0.65,60.46) (0.6571,60.43) (0.6643,60.45) (0.6714,60.63) (0.6786,60.95) (0.6857,61.21) (0.6929,61.13) (0.7,60.56) (0.7071,59.52) (0.7143,58.18) (0.7214,56.79) (0.7286,55.51) (0.7357,54.39) (0.7429,53.35) (0.75,52.41) (0.7571,51.71) (0.7643,51.34) (0.7714,51.34) (0.7786,51.8) (0.7857,52.9) (0.7929,54.5) (0.8,55.89) (0.8071,56.1) (0.8143,54.58) (0.8214,51.59) (0.8286,47.89) (0.8357,44.05) (0.8429,40.22) (0.85,36.22) (0.8571,31.89) (0.8643,27.3) (0.8714,22.73) (0.8786,18.49) (0.8857,14.8) (0.8929,11.69) (0.9,9.177) (0.9071,7.279) (0.9143,6.026) (0.9214,5.375) (0.9286,5.154) (0.9357,5.102) (0.9429,4.956) (0.95,4.535) (0.9571,3.79) (0.9643,2.813) (0.9714,1.81) (0.9786,0.9887) (0.9857,0.4522) (0.9929,0.1713) (1,0.05334)}
\def\lmDistVoidCV{(0,0.6258) (0.007143,0.9489) (0.01429,1.303) (0.02143,1.671) (0.02857,2.061) (0.03571,2.513) (0.04286,3.081) (0.05,3.816) (0.05714,4.73) (0.06429,5.791) (0.07143,6.958) (0.07857,8.241) (0.08571,9.709) (0.09286,11.47) (0.1,13.62) (0.1071,16.24) (0.1143,19.41) (0.1214,23.21) (0.1286,27.73) (0.1357,33.12) (0.1429,39.66) (0.15,47.82) (0.1571,58.14) (0.1643,71.16) (0.1714,87.38) (0.1786,107.3) (0.1857,131.4) (0.1929,160) (0.2,193.1) (0.2071,230.6) (0.2143,272) (0.2214,316.7) (0.2286,363.5) (0.2357,411) (0.2429,457) (0.25,499.1) (0.2571,534.3) (0.2643,560.2) (0.2714,574.2) (0.2786,575) (0.2857,562.4) (0.2929,537.3) (0.3,501.8) (0.3071,459.1) (0.3143,412.6) (0.3214,365.9) (0.3286,321.6) (0.3357,281.5) (0.3429,246.2) (0.35,216.1) (0.3571,191) (0.3643,170.4) (0.3714,153.4) (0.3786,139.4) (0.3857,127.5) (0.3929,117.5) (0.4,108.9) (0.4071,101.6) (0.4143,95.13) (0.4214,89.33) (0.4286,83.99) (0.4357,79.02) (0.4429,74.44) (0.45,70.31) (0.4571,66.6) (0.4643,63.26) (0.4714,60.21) (0.4786,57.42) (0.4857,54.85) (0.4929,52.5) (0.5,50.36) (0.5071,48.4) (0.5143,46.62) (0.5214,45.01) (0.5286,43.61) (0.5357,42.5) (0.5429,41.71) (0.55,41.12) (0.5571,40.56) (0.5643,39.91) (0.5714,39.23) (0.5786,38.71) (0.5857,38.54) (0.5929,38.78) (0.6,39.39) (0.6071,40.23) (0.6143,41.19) (0.6214,42.16) (0.6286,43.06) (0.6357,43.86) (0.6429,44.53) (0.65,45.07) (0.6571,45.5) (0.6643,45.85) (0.6714,46.14) (0.6786,46.29) (0.6857,46.19) (0.6929,45.69) (0.7,44.76) (0.7071,43.56) (0.7143,42.43) (0.7214,41.71) (0.7286,41.54) (0.7357,41.81) (0.7429,42.23) (0.75,42.58) (0.7571,42.8) (0.7643,43.03) (0.7714,43.5) (0.7786,44.47) (0.7857,45.96) (0.7929,47.65) (0.8,48.94) (0.8071,49.23) (0.8143,48.15) (0.8214,45.65) (0.8286,41.96) (0.8357,37.48) (0.8429,32.66) (0.85,27.88) (0.8571,23.38) (0.8643,19.23) (0.8714,15.45) (0.8786,12.17) (0.8857,9.482) (0.8929,7.362) (0.9,5.603) (0.9071,4.017) (0.9143,2.592) (0.9214,1.451) (0.9286,0.6887) (0.9357,0.2731) (0.9429,0.08978) (0.95,0.02434) (0.9571,0.005426) (0.9643,0.0009926) (0.9714,0.0001488) (0.9786,1.824e-05) (0.9857,1.827e-06) (0.9929,1.492e-07) (1,9.923e-09)}
\def\lmDistNodeFill{(-0.12,0) -- (-0.12,34.55) -- (0.12,34.55) -- (0.12,0) -- (0.88,0) -- (0.88,27.18) -- (1.12,27.18) -- (1.12,0) -- (1.88,0) -- (1.88,18.06) -- (2.12,18.06) -- (2.12,0) -- (2.88,0) -- (2.88,10.03) -- (3.12,10.03) -- (3.12,0) -- (3.88,0) -- (3.88,5.20) -- (4.12,5.20) -- (4.12,0) -- (4.88,0) -- (4.88,2.45) -- (5.12,2.45) -- (5.12,0) -- cycle}
\def\lmDistNodeBars{(-0.12,0) -- (-0.12,34.55) -- (0.12,34.55) -- (0.12,0) (0.88,0) -- (0.88,27.18) -- (1.12,27.18) -- (1.12,0) (1.88,0) -- (1.88,18.06) -- (2.12,18.06) -- (2.12,0) (2.88,0) -- (2.88,10.03) -- (3.12,10.03) -- (3.12,0) (3.88,0) -- (3.88,5.20) -- (4.12,5.20) -- (4.12,0) (4.88,0) -- (4.88,2.45) -- (5.12,2.45) -- (5.12,0)}
\def\lmDistNodeRef{(0.15,0) -- (0.15,30.09) -- (0.39,30.09) -- (0.39,0) (1.15,0) -- (1.15,29.16) -- (1.39,29.16) -- (1.39,0) (2.15,0) -- (2.15,8.61) -- (2.39,8.61) -- (2.39,0) (3.15,0) -- (3.15,11.92) -- (3.39,11.92) -- (3.39,0) (4.15,0) -- (4.15,8.62) -- (4.39,8.62) -- (4.39,0) (5.15,0) -- (5.15,2.81) -- (5.39,2.81) -- (5.39,0)}
\def\lmDistNodeRefFill{(0.15,0) -- (0.15,30.09) -- (0.39,30.09) -- (0.39,0) -- (1.15,0) -- (1.15,29.16) -- (1.39,29.16) -- (1.39,0) -- (2.15,0) -- (2.15,8.61) -- (2.39,8.61) -- (2.39,0) -- (3.15,0) -- (3.15,11.92) -- (3.39,11.92) -- (3.39,0) -- (4.15,0) -- (4.15,8.62) -- (4.39,8.62) -- (4.39,0) -- (5.15,0) -- (5.15,2.81) -- (5.39,2.81) -- (5.39,0) -- cycle}
\def\lmDistNodeRv{(-0.39,0) -- (-0.39,31.48) -- (-0.15,31.48) -- (-0.15,0) (0.61,0) -- (0.61,29.67) -- (0.85,29.67) -- (0.85,0) (1.61,0) -- (1.61,17.10) -- (1.85,17.10) -- (1.85,0) (2.61,0) -- (2.61,8.51) -- (2.85,8.51) -- (2.85,0) (3.61,0) -- (3.61,8.35) -- (3.85,8.35) -- (3.85,0) (4.61,0) -- (4.61,1.88) -- (4.85,1.88) -- (4.85,0)}
\def\lmDistNodeRvFill{(-0.39,0) -- (-0.39,31.48) -- (-0.15,31.48) -- (-0.15,0) -- (0.61,0) -- (0.61,29.67) -- (0.85,29.67) -- (0.85,0) -- (1.61,0) -- (1.61,17.10) -- (1.85,17.10) -- (1.85,0) -- (2.61,0) -- (2.61,8.51) -- (2.85,8.51) -- (2.85,0) -- (3.61,0) -- (3.61,8.35) -- (3.85,8.35) -- (3.85,0) -- (4.61,0) -- (4.61,1.88) -- (4.85,1.88) -- (4.85,0) -- cycle}
\def\lmDistNodeMax{36.62}
\def\lmDistDimFill{(-0.12,0) -- (-0.12,3.61) -- (0.12,3.61) -- (0.12,0) -- (0.88,0) -- (0.88,29.44) -- (1.12,29.44) -- (1.12,0) -- (1.88,0) -- (1.88,35.48) -- (2.12,35.48) -- (2.12,0) -- (2.88,0) -- (2.88,31.48) -- (3.12,31.48) -- (3.12,0) -- cycle}
\def\lmDistDimBars{(-0.12,0) -- (-0.12,3.61) -- (0.12,3.61) -- (0.12,0) (0.88,0) -- (0.88,29.44) -- (1.12,29.44) -- (1.12,0) (1.88,0) -- (1.88,35.48) -- (2.12,35.48) -- (2.12,0) (2.88,0) -- (2.88,31.48) -- (3.12,31.48) -- (3.12,0)}
\def\lmDistDimRef{(0.15,0) -- (0.15,4.78) -- (0.39,4.78) -- (0.39,0) (1.15,0) -- (1.15,26.81) -- (1.39,26.81) -- (1.39,0) (2.15,0) -- (2.15,21.99) -- (2.39,21.99) -- (2.39,0) (3.15,0) -- (3.15,46.42) -- (3.39,46.42) -- (3.39,0)}
\def\lmDistDimRefFill{(0.15,0) -- (0.15,4.78) -- (0.39,4.78) -- (0.39,0) -- (1.15,0) -- (1.15,26.81) -- (1.39,26.81) -- (1.39,0) -- (2.15,0) -- (2.15,21.99) -- (2.39,21.99) -- (2.39,0) -- (3.15,0) -- (3.15,46.42) -- (3.39,46.42) -- (3.39,0) -- cycle}
\def\lmDistDimRv{(-0.39,0) -- (-0.39,3.21) -- (-0.15,3.21) -- (-0.15,0) (0.61,0) -- (0.61,26.75) -- (0.85,26.75) -- (0.85,0) (1.61,0) -- (1.61,35.50) -- (1.85,35.50) -- (1.85,0) (2.61,0) -- (2.61,34.54) -- (2.85,34.54) -- (2.85,0)}
\def\lmDistDimRvFill{(-0.39,0) -- (-0.39,3.21) -- (-0.15,3.21) -- (-0.15,0) -- (0.61,0) -- (0.61,26.75) -- (0.85,26.75) -- (0.85,0) -- (1.61,0) -- (1.61,35.50) -- (1.85,35.50) -- (1.85,0) -- (2.61,0) -- (2.61,34.54) -- (2.85,34.54) -- (2.85,0) -- cycle}
\def\lmDistDimMax{49.21}
\def\lmDistMetals{Zn,Cd,Cu,Co,Al,Ag}
\def\lmDistMetalFill{(-0.12,0) -- (-0.12,30.51) -- (0.12,30.51) -- (0.12,0) -- (0.88,0) -- (0.88,16.11) -- (1.12,16.11) -- (1.12,0) -- (1.88,0) -- (1.88,14.81) -- (2.12,14.81) -- (2.12,0) -- (2.88,0) -- (2.88,5.89) -- (3.12,5.89) -- (3.12,0) -- (3.88,0) -- (3.88,4.03) -- (4.12,4.03) -- (4.12,0) -- (4.88,0) -- (4.88,3.03) -- (5.12,3.03) -- (5.12,0) -- cycle}
\def\lmDistMetalBars{(-0.12,0) -- (-0.12,30.51) -- (0.12,30.51) -- (0.12,0) (0.88,0) -- (0.88,16.11) -- (1.12,16.11) -- (1.12,0) (1.88,0) -- (1.88,14.81) -- (2.12,14.81) -- (2.12,0) (2.88,0) -- (2.88,5.89) -- (3.12,5.89) -- (3.12,0) (3.88,0) -- (3.88,4.03) -- (4.12,4.03) -- (4.12,0) (4.88,0) -- (4.88,3.03) -- (5.12,3.03) -- (5.12,0)}
\def\lmDistMetalRef{(0.15,0) -- (0.15,24.45) -- (0.39,24.45) -- (0.39,0) (1.15,0) -- (1.15,13.42) -- (1.39,13.42) -- (1.39,0) (2.15,0) -- (2.15,14.71) -- (2.39,14.71) -- (2.39,0) (3.15,0) -- (3.15,4.81) -- (3.39,4.81) -- (3.39,0) (4.15,0) -- (4.15,5.41) -- (4.39,5.41) -- (4.39,0) (5.15,0) -- (5.15,5.70) -- (5.39,5.70) -- (5.39,0)}
\def\lmDistMetalRefFill{(0.15,0) -- (0.15,24.45) -- (0.39,24.45) -- (0.39,0) -- (1.15,0) -- (1.15,13.42) -- (1.39,13.42) -- (1.39,0) -- (2.15,0) -- (2.15,14.71) -- (2.39,14.71) -- (2.39,0) -- (3.15,0) -- (3.15,4.81) -- (3.39,4.81) -- (3.39,0) -- (4.15,0) -- (4.15,5.41) -- (4.39,5.41) -- (4.39,0) -- (5.15,0) -- (5.15,5.70) -- (5.39,5.70) -- (5.39,0) -- cycle}
\def\lmDistMetalRv{(-0.39,0) -- (-0.39,26.30) -- (-0.15,26.30) -- (-0.15,0) (0.61,0) -- (0.61,14.86) -- (0.85,14.86) -- (0.85,0) (1.61,0) -- (1.61,14.35) -- (1.85,14.35) -- (1.85,0) (2.61,0) -- (2.61,5.57) -- (2.85,5.57) -- (2.85,0) (3.61,0) -- (3.61,4.04) -- (3.85,4.04) -- (3.85,0) (4.61,0) -- (4.61,5.08) -- (4.85,5.08) -- (4.85,0)}
\def\lmDistMetalRvFill{(-0.39,0) -- (-0.39,26.30) -- (-0.15,26.30) -- (-0.15,0) -- (0.61,0) -- (0.61,14.86) -- (0.85,14.86) -- (0.85,0) -- (1.61,0) -- (1.61,14.35) -- (1.85,14.35) -- (1.85,0) -- (2.61,0) -- (2.61,5.57) -- (2.85,5.57) -- (2.85,0) -- (3.61,0) -- (3.61,4.04) -- (3.85,4.04) -- (3.85,0) -- (4.61,0) -- (4.61,5.08) -- (4.85,5.08) -- (4.85,0) -- cycle}
\def\lmDistMetalMax{32.34}
\def\lmDistTopos{sql,pcu,hcb,bpq,kgd,dia}
\def\lmDistTopoFill{(-0.12,0) -- (-0.12,30.55) -- (0.12,30.55) -- (0.12,0) -- (0.88,0) -- (0.88,15.06) -- (1.12,15.06) -- (1.12,0) -- (1.88,0) -- (1.88,10.43) -- (2.12,10.43) -- (2.12,0) -- (2.88,0) -- (2.88,3.17) -- (3.12,3.17) -- (3.12,0) -- (3.88,0) -- (3.88,6.89) -- (4.12,6.89) -- (4.12,0) -- (4.88,0) -- (4.88,2.93) -- (5.12,2.93) -- (5.12,0) -- cycle}
\def\lmDistTopoBars{(-0.12,0) -- (-0.12,30.55) -- (0.12,30.55) -- (0.12,0) (0.88,0) -- (0.88,15.06) -- (1.12,15.06) -- (1.12,0) (1.88,0) -- (1.88,10.43) -- (2.12,10.43) -- (2.12,0) (2.88,0) -- (2.88,3.17) -- (3.12,3.17) -- (3.12,0) (3.88,0) -- (3.88,6.89) -- (4.12,6.89) -- (4.12,0) (4.88,0) -- (4.88,2.93) -- (5.12,2.93) -- (5.12,0)}
\def\lmDistTopoRef{(0.15,0) -- (0.15,21.95) -- (0.39,21.95) -- (0.39,0) (1.15,0) -- (1.15,20.52) -- (1.39,20.52) -- (1.39,0) (2.15,0) -- (2.15,4.87) -- (2.39,4.87) -- (2.39,0) (3.15,0) -- (3.15,6.85) -- (3.39,6.85) -- (3.39,0) (4.15,0) -- (4.15,2.83) -- (4.39,2.83) -- (4.39,0) (5.15,0) -- (5.15,4.58) -- (5.39,4.58) -- (5.39,0)}
\def\lmDistTopoRefFill{(0.15,0) -- (0.15,21.95) -- (0.39,21.95) -- (0.39,0) -- (1.15,0) -- (1.15,20.52) -- (1.39,20.52) -- (1.39,0) -- (2.15,0) -- (2.15,4.87) -- (2.39,4.87) -- (2.39,0) -- (3.15,0) -- (3.15,6.85) -- (3.39,6.85) -- (3.39,0) -- (4.15,0) -- (4.15,2.83) -- (4.39,2.83) -- (4.39,0) -- (5.15,0) -- (5.15,4.58) -- (5.39,4.58) -- (5.39,0) -- cycle}
\def\lmDistTopoRv{(-0.39,0) -- (-0.39,29.74) -- (-0.15,29.74) -- (-0.15,0) (0.61,0) -- (0.61,13.75) -- (0.85,13.75) -- (0.85,0) (1.61,0) -- (1.61,10.48) -- (1.85,10.48) -- (1.85,0) (2.61,0) -- (2.61,3.50) -- (2.85,3.50) -- (2.85,0) (3.61,0) -- (3.61,6.83) -- (3.85,6.83) -- (3.85,0) (4.61,0) -- (4.61,2.87) -- (4.85,2.87) -- (4.85,0)}
\def\lmDistTopoRvFill{(-0.39,0) -- (-0.39,29.74) -- (-0.15,29.74) -- (-0.15,0) -- (0.61,0) -- (0.61,13.75) -- (0.85,13.75) -- (0.85,0) -- (1.61,0) -- (1.61,10.48) -- (1.85,10.48) -- (1.85,0) -- (2.61,0) -- (2.61,3.50) -- (2.85,3.50) -- (2.85,0) -- (3.61,0) -- (3.61,6.83) -- (3.85,6.83) -- (3.85,0) -- (4.61,0) -- (4.61,2.87) -- (4.85,2.87) -- (4.85,0) -- cycle}
\def\lmDistTopoMax{32.38}